\documentclass[intlimits,twoside,a4paper]{article}
\usepackage[utf8]{inputenc}
\usepackage[normalem]{ulem}
\usepackage[eqsecnum]{cmpj3}

\issue{2026}{29}{4}{43606}
\doinumber{10.5488/CMP.29.43606}

\usepackage{bm}

\newcommand{\ps}{\,\textrm{ps}}
\newcommand{\fs}{\,\textrm{fs}}

\title[Curcumin solutions in water--ethanol solvent]
{Solvent composition effects on curcumin aggregation in water--ethanol mixtures: A molecular dynamics study\thanks{Dedicated to the 70th birthday of Dr. A. Trokhymchuk}}

\author[T.~Patsahan, J.~Ilnytskyi, O.~Pizio]
{T.~Patsahan\orcid{0000-0002-7870-2219}\refaddr{label1,label1ex},
J.~Ilnytskyi \orcid{0000-0002-1868-5648}\refaddr{label1,label1ex},
O.~Pizio\orcid{0000-0001-8333-4652}\refaddr{label2}\thanks{Corresponding author:~\email{oapizio@gmail.com}
}}
\addresses{
    \addr{label1} Yukhnovskii Institute for Condensed Matter Physics of the National Academy of Sciences of Ukraine, 1~Svientsitskii~Str., 79011 Lviv, Ukraine
    \addr{label1ex} Institute of Applied Mathematics and Fundamental Sciences, Lviv Polytechnic National University, 12~S.~Bandera Str., 79013 Lviv, Ukraine
    \addr{label2} Instituto de Qu\'{i}mica, Universidad Nacional Aut\'{o}noma de M\'{e}xico, 
   Circuito Exterior s/n, Coyoac\'{a}n, 04510, CDMX, M\'{e}xico}
   
\Keywords{curcumin, molecular dynamics, united atom model, water, ethanol, clusters}
\date{Received 18 September 2026; revised 19 October 2026; accepted 23 November 2026; published 30~December~2026}
\begin{document}

\maketitle

\begin{abstract}
We explore aspects of the microscopic structure of curcumin solutions in a water--ethanol solvent of variable composition. Molecular dynamics simulations are used for this purpose. The model comprises the OPLS-UA-type model for the enol tautomer of curcumin, the UAM-EW model for ethanol and the TIP4P/$\varepsilon$ water model. The accuracy of the description of pure water--ethanol solvent properties is evaluated by comparison with experimental data.
Next, we show that the curcumin solutions under study may be considered dilute.
The radial distribution functions for the centers of mass of curcumin molecules and the running coordination numbers are analysed. The aggregation of curcumin molecules into clusters upon changes in solvent composition is elucidated in terms of histograms of cluster size distributions. Changes in the distributions of water and ethanol species around curcumin molecules are investigated.
The possibility of relating predictions of the model to experimental findings used to interpret clustering is discussed.
\printkeywords
%
%
\end{abstract}

\section{Introduction}

This study is focused on the description of properties of liquid solutions 
containing a small number of curcumin solutes in water--ethanol solvent with different
composition.
Curcumin is a natural product with various biomedical applications due to its
antioxidant and anti-inflammatory effects, as well as a metal chelator that is capable to bind
to transition metal ions like iron and copper~\cite{Curc-chel,Cheche2}, besides a number of other 
applications. This topic generated an enormous amount of research contributions, see e.g.,~\cite{xx1,xx2,xx3,xx4,xx5,xx6}
as a few examples related to the present work.
Curcumin is highly hydrophobic, which results in the problem of bioavailability.
Therefore, several studies are focused on the design of solvent blends 
to enhance solubility and delivery properties of curcumin species~\cite{yy1,yy2,yy3}.
Most frequently, the organic solvents, such as the dimethylsulfoxide, acetonitrile, methanol,
ethanol and molecules with a more complex architecture,
are used as co-solvents in the experimental works~\cite{freitas,lechinski}.
In spite of valuable insights into the properties and behavior of curcumin solutions 
resulting from the experiments using various techniques, a more comprehensive and
fundamental description of these complex systems should follow from modern theoretical tools.
These approaches involve quantum chemistry methodology and molecular dynamics (MD) simulations.
At present, theoretical predictions and comparisons with experimental data
are not conclusive in several aspects. Moreover, the performed computer simulations 
mainly concern one-component solvent, water in the majority of cases, and involve 
force fields for curcumin species with different levels of sophistication
generated by software packages~\cite{zz1,zz2,zz3,zz4,zz5}. Usually, dilute
curcumin solutions  containing solely a few curcumin solute particles were considered.

In the work from this laboratory, Ilnytskyi et al. developed a simpler, 
OPLS-united atom (UA) model
for curcumin molecule~\cite{Ilny-2016} using the OPLS database~\cite{OPLS-1996}.
The model was tested in vacuum and for a single molecule in aqueous medium
using MD simulations~\cite{Ilny-2016}.
Next, to get ampler insights, the model for single curcumin molecules
was tested in methanol and in dimethylsulfoxide (DMSO) solvents,
apart from water, in~\cite{Pat-2017}.
The trends in the model behavior, obtained within this framework, agree qualitatively 
with those obtained by other researchers.
Further, in the recent work from this laboratory~\cite{Pat-2021},
we focused on the systems with a larger number of curcumin molecules in water, exploring
clustering of solute curcumin species in detail. 
Finally, the system comprising curcumin solutes in 
the solvent composed of water and aprotic DMSO solvent was studied.
The main issue of that work was describing how curcumin molecules form clusters 
when one increases the water content in the two-component solvent~\cite{Pat-2023}.

Recently, the aggregation of the enol tautomer of two and four curcumin molecules 
in water, ethanol and water--ethanol mixture at a specific solvent composition
was investigated in~\cite{Santos-2023} using MD simulations with the GAFF2
force field for curcumin species.
In the mixed solvent, these authors observed association and dissociation of enol-curcumin pairs,
indicating a reduced dimer stability compared with pure water. 
On the other hand, laboratory investigation of dilute curcumin solution 
 {at micromolar concentrations}
in water--ethanol solvent was performed in~\cite{freitas}.
In this study, the so-called critical water aggregation percentage (CWAP)
was evaluated using spectroscopic analysis and chemometric software.
The CWAP was defined as the value of  water
fraction at which curcumin monomers predominate over their aggregates.
These computer simulation and experimental findings motivated us to perform
a more detailed investigation of the dependence of the behavior of curcumin solutes
in water--ethanol solvent upon changes of composition.

The present work is a continuation of our project focused on the properties of curcumin solutions 
reported in~\cite{Ilny-2016,Pat-2017,Pat-2021,Pat-2023}. 
The systems examined in this study are dilute curcumin solutions in water--ethanol 
solvent with variable composition, ranging from the pure ethanol to pure water.
These are similar to the ones considered previously in~\cite{Pat-2023}, but are closely related to
the experimental setup~\cite{freitas} and computer simulations presented in~\cite{Santos-2023}. 
We aim to clarify the behavior of curcumin solute via atomistic computer simulations,
and to reveal self-assembly and solvation of curcumin molecules in water--ethanol solvent.

\section{Model and simulation details}

Molecular dynamics computer simulations of curcumin molecules in water--ethanol
solvent with variable composition  was performed
in the isothermal-isobaric (NPT) ensemble at a temperature of $298.15$~K 
and at a pressure of $1$~bar.
The GROMACS simulation software \cite{gromacs} version 5.1.4 was used.

\begin{figure}[!ht]
\begin{center}
\includegraphics[width=0.5\textwidth,angle=0,clip=true]{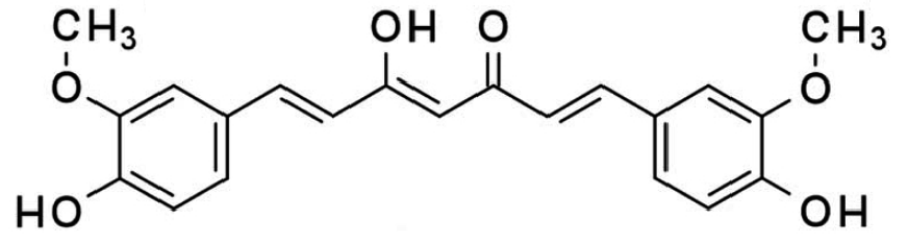}
\caption{\label{fig:enol} Chemical structure of the enol form of curcumin molecule.}
\end{center}
\end{figure}

The model for curcumin molecule is taken from~\cite{Ilny-2016}, it is of
the OPLS-united atom (UA) type~\cite{OPLS-1996}.
Water and ethanol are described in the framework of TIP4P/$\varepsilon$~\cite{fuentes} 
and UAM-EW model~\cite{melgarejo}, respectively. This combination of successful models for both solvent
species is used for curcumin solutions for the first time. 
Similarly to our previous works, we restrict attention to the enol tautomer of curcumin.
This structure is dominant in solids and in various solvents as
documented in the literature~\cite{slabber,kolev}.
The chemical structure of this form for the curcumin molecule is given in figure~\ref{fig:enol}.

Parameters of the force field for curcumin molecule were given already in the supporting information
file to~\cite{Ilny-2016}. All bonds in the curcumin model, as well as 
for the UAM-EW ethanol model, 
are considered as rigid and accounted for via constraints,
using the LINCS algorithm implemented in GROMACS. As common, the SETTLE algorithm 
was used in modelling of water.

Technical details of the simulation procedure are the same as in~\cite{Pat-2017,Pat-2021}.
The geometric combination rules were applied to determine the parameters for the cross interactions
(rule~3 of GROMACS software). To evaluate Coulomb interactions contributions, the particle
mesh Ewald procedure was used (fourth-order spline interpolation and grid spacing 
for the fast Fourier transform equal to $0.12$~nm).
The cut-off distance both for Coulomb and Lennard-Jones interactions was chosen equal to $1.1$~nm.
The van der Waals tail correction terms to the energy and pressure were taken into account.

For each system a periodic cubic simulation box was 
set up with $N_\mathrm{tot}=3000$ molecules,
$N_\mathrm{tot}= N_\mathrm{cur}+N_\mathrm{wat}+N_\mathrm{eth}$, 
where ``cur'', ``wat'', and ``eth'' stand for curcumin, water, and ethanol molecules, respectively. 
Principal results of
our calculations are obtained for the cases of $8$ and $12$ curcumin molecules,
$N_\mathrm{cur}$ = $8$ and $12$, i.e., the mole fraction of solute species, 
$X_\mathrm{cur} = N_\mathrm{cur}/N_\mathrm{tot}$, is fixed at $X_\mathrm{cur} \approx 0.0027$ and $X_\mathrm{cur} = 0.004$,
respectively. 
Hence, the statistics of correlations between solute molecules can be captured 
with reasonable accuracy. In the series of runs of the present study  we focus on the effects 
of the composition changes of the solvent. 
 {Auxiliary information concerning concentrations of species in the investigated systems is given in the Appendix.}

The initial configuration of particles was prepared by first introducing
$N_\mathrm{cur}$ molecules into the simulation box at random positions.
Next, $N_\mathrm{eth}$ and $N_\mathrm{wat}$ molecules
were added into the box.
Each of the systems  underwent the energy minimization to remove
possible overlap of atoms in the starting configuration. This was done by applying the steepest
descent algorithm. After the minimization procedure, we performed equilibration of each system with
the time duration of $3$~ns at $298.15$~K and $1$~bar using a small time step $0.1$~fs.
The Berendsen thermostat with the time coupling constant of $0.1$~ps, and isotropic
Berendsen barostat with the time constant of $2$~ps were applied.
The compressibility parameter that characterizes water was taken 
equal to $4.5\cdot 10^{-5}$ bar$^{-1}$ in all simulation runs. 

After equilibration, the production runs were performed. We used the V-rescale thermostat
with the time coupling constant of $0.5\ps$ and the Parrinello-Rahman barostat with the time
constant of $2$~ps to perform production runs. The time step was chosen to be $2\fs$.
The results were collected from the production runs with the total time duration 
between $200$ and $300$~ns.

\section{Results and discussion}

\subsection{Composition trends in ethanol--water mixture}

\begin{figure}[!ht]
\begin{center}
\includegraphics[height=6.0cm,clip]{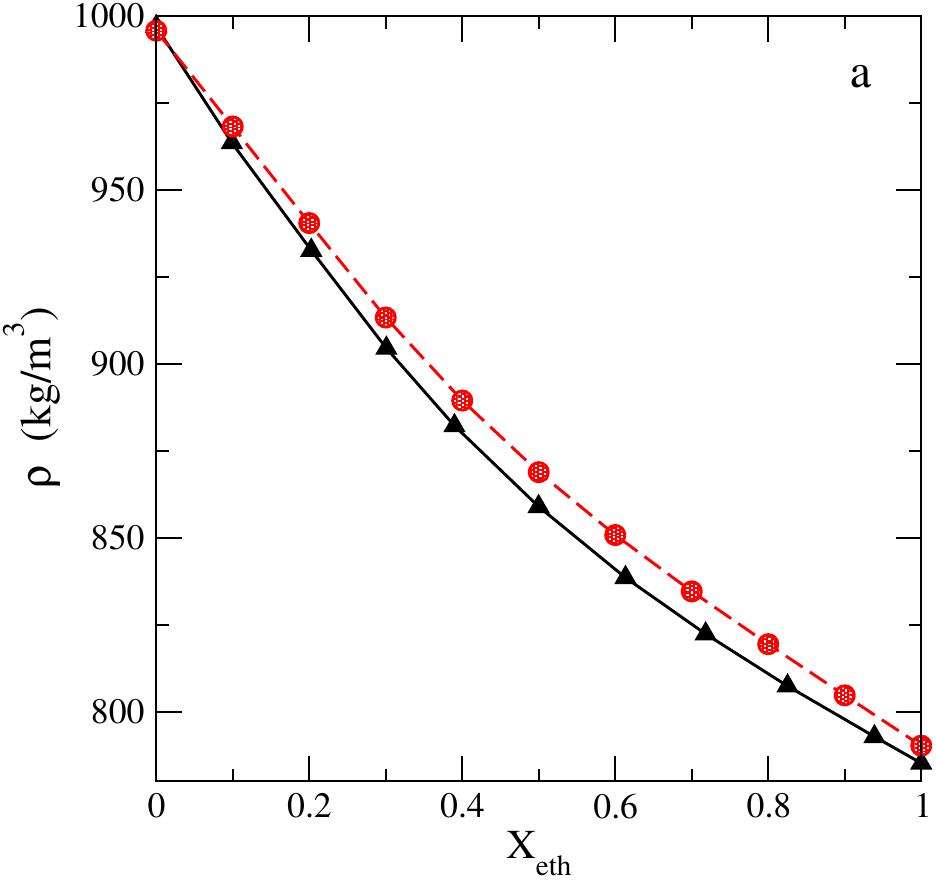}
\includegraphics[height=6.0cm,clip]{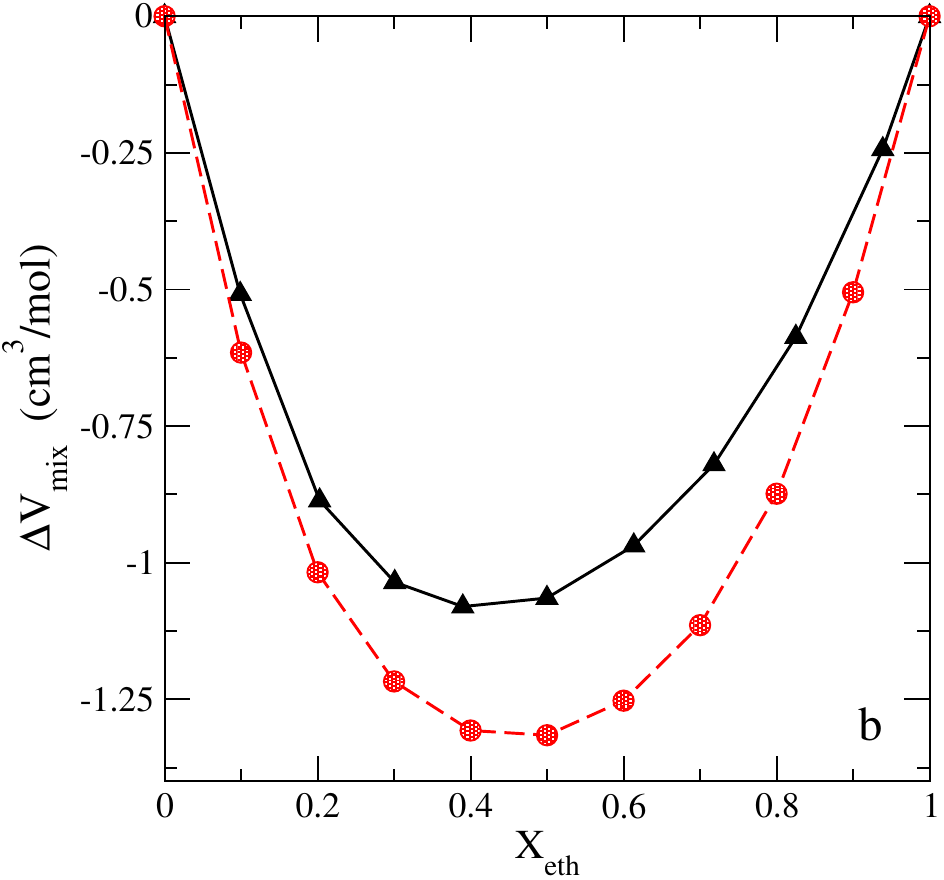}\\
\includegraphics[height=6.0cm,clip]{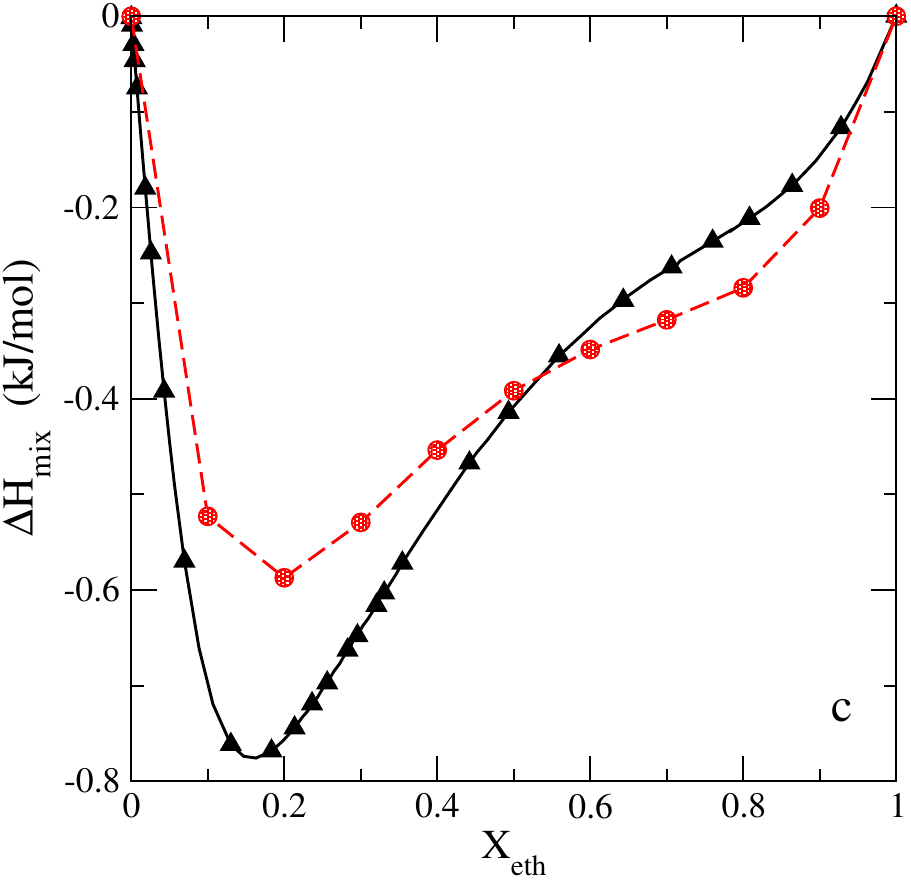}
\includegraphics[height=6.0cm,clip]{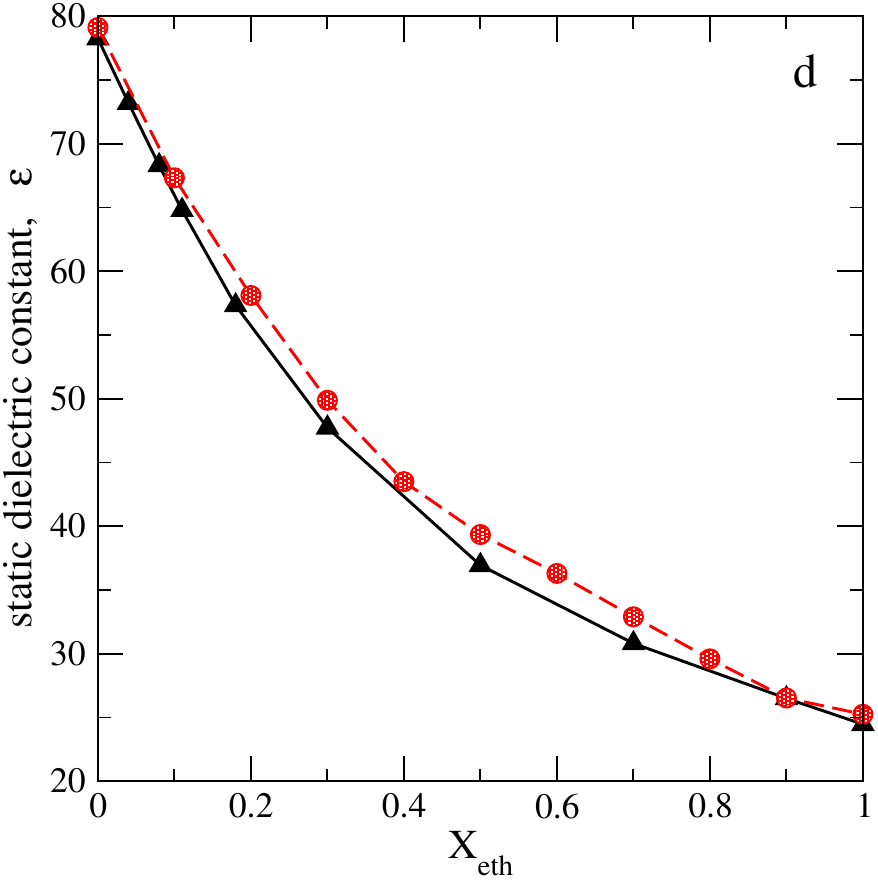}
\begin{caption}{(Colour online) Composition dependence of density (panel~a),
of the excess molar volume (panel~b), of the excess mixing enthalpy (panel~c),
and the static dielectric constant (panel~d)
for ethanol--water mixture. Experimental data in panels a and b are taken from~\cite{hervello}, 
whereas in panels~c and d from~\cite{costigan} and \cite{buchner},
respectively. The simulation results are shown as red circles and the experimental
data --- as black triangles in all panels.
\label{fig:sol-den}
}
\end{caption}
\end{center}
\end{figure}

Previous studies of curcumin in water~\cite{Pat-2021} 
and of water--ethanol mixtures~\cite{benavides} from this laboratory were performed by using
various water models, and different combination rules. Here, we restrict ourselves to the 
single set of models of species that form the solution, namely
curcumin, ethanol and water, and solely to the geometric combination rules (CR3), as mentioned 
in the previous section. If the number of curcumin solute molecules is small, then the
overall properties of the solution, e.g., the density, the dielectric constant, 
the surface tension and shear viscosity, 
should be principally determined by the solvent. 
Therefore, we would like to show
first that the properties of the binary solvent (water--ethanol) 
with chosen modelling approach, are described appropriately
and accurately. A set of results following from this kind of tests 
for the systems with $N_\mathrm{cur}=0$, $N_\mathrm{eth}+N_\mathrm{wat}=3000$, is shown 
in figure~\ref{fig:sol-den}. In each case a comparison with experimental data is performed.

We observe that the simulation results describing composition dependence, 
for each of the properties shown in figure~\ref{fig:sol-den}, are in reasonable 
agreement with experimental data. Namely, the solution density
as a function of ethanol mole fraction, 
$X_\mathrm{eth} = N_\mathrm{eth}/N_\mathrm{tot}$, is described appropriately, figure~\ref{fig:sol-den}a.
The experimental mixing properties, in terms of the excess mixing volume and of excess
mixing enthalpy, see e.g.,~\cite{benavides} for the definition of $\Delta V_\mathrm{mix}$
and of $\Delta H_\mathrm{mix}$,
are reproduced by simulations reasonably well. The magnitude of the negative excess mixing volume
from simulations is slightly overestimated in the entire composition interval. However,
the maximum deviation from ideal mixing is reproduced at equimolar
composition, $X_\mathrm{eth} \approx 0.5$, sufficiently well, see figure~\ref{fig:sol-den}b.  
The excess mixing enthalpy exhibits maximum 
deviation from ideality at $X_\mathrm{eth} \approx 0.2$, figure~\ref{fig:sol-den}c. 
Peculiar shape of the $\Delta H_\mathrm{mix}$
dependence on $X_\mathrm{eth}$ for the two-component solvent in question, 
as provided by simulations, 
is in qualitative agreement with laboratory measurements~\cite{costigan}.
The entire curve for the static dielectric constant, $\varepsilon (X_\mathrm{eth})$, 
obtained in the simulations is close to the experimental data, see figure~\ref{fig:sol-den}d.
Both the water model, TIP4P/$\varepsilon$, and the ethanol model, UAM-EW,
yield quite accurate values for $\varepsilon$ for each species. This property
is indispensable to describe the capability of the solvent to dissolve solute
species of different polarity.

\begin{figure}[!ht]
\begin{center}
\includegraphics[height=6.0cm,clip]{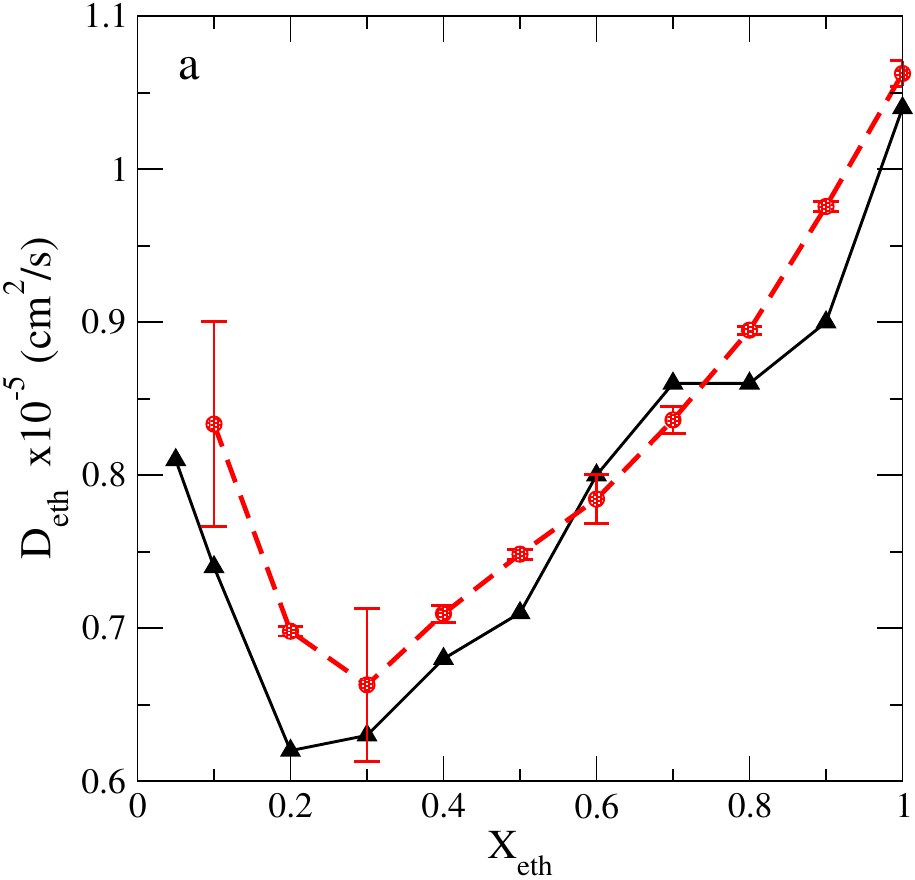}
\includegraphics[height=6.0cm,clip]{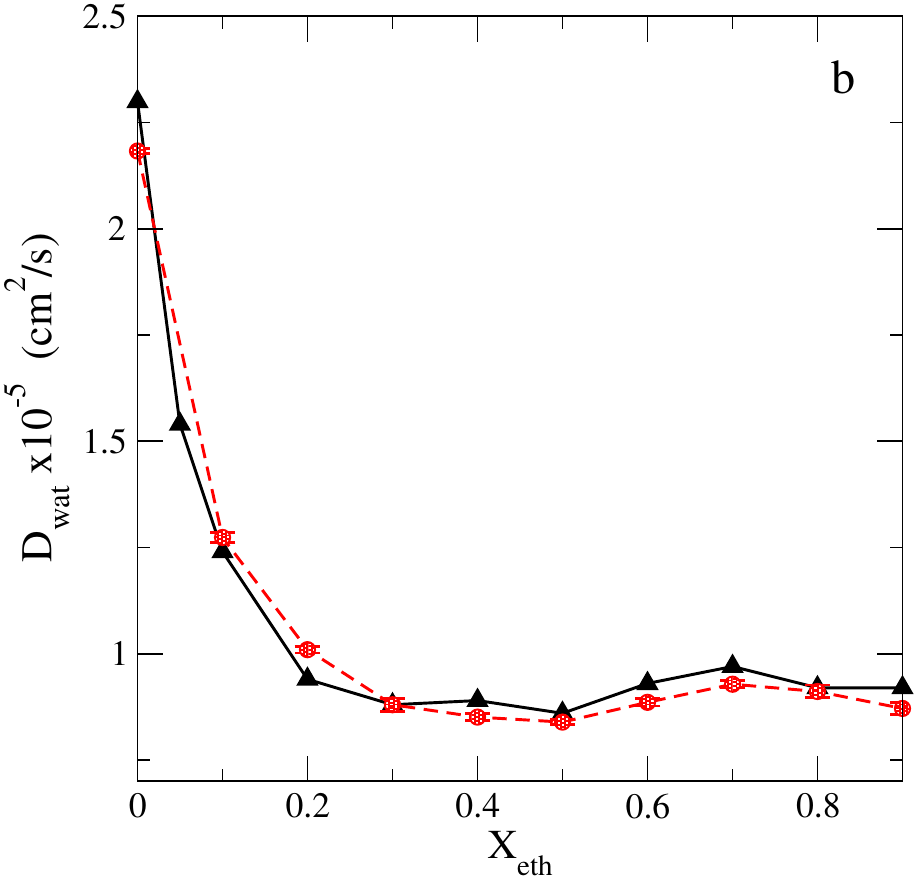}
\begin{caption}{(Colour online) Composition dependence of the self-diffusion coefficients
of species in ethanol--water mixture. Experimental data (black triangles) 
are from~\cite{price} in both panels. The simulation results are shown by red circles.
}
\label{fig:sol_dif}
\end{caption}
\end{center}
\end{figure}

Moreover, the self-diffusion coefficients of ethanol and water species, 
obtained from the analysis of the mean square displacements along the molecular paths, 
agree well with
experimental data in the entire composition interval, see figure~\ref{fig:sol_dif}.
The self-diffusion coefficient of ethanol species, $D_\mathrm{eth}$, is sensitive to the
composition changes in the entire interval of $X_\mathrm{eth}$, figure~\ref{fig:sol_dif}a. On the other hand,
the self-diffusion coefficient for water, $D_\mathrm{wat}$, strongly depends on $X_\mathrm{eth}$
for water-rich mixtures, $X_\mathrm{eth} < 0.3$, figure~\ref{fig:sol_dif}b. At higher amounts of ethanol in the
solvent, the $D_\mathrm{wat}$ changes much less. 

In summary, we are confident that the properties of the binary solvent are well described.
We have not performed extensive simulations to check the accuracy of the surface tension 
and of the shear viscosity of two-component solvent in question, however.

Next, let us turn our attention to the description of the systems containing 
a small amount of curcumin solutes.

\subsection{Composition trends in dilute curcumin solutions with ethanol--water solvent}

We would like to demonstrate that addition of a small number of curcumin molecules
to the solvent has a small or negligible effect on the overall properties 
of such a solution, and its behavior is completely determined by the solvent. 
Therefore, we can consider such solutions as dilute curcumin liquid solutions.
It is worth noting that we cannot resort to the calculations of the excess mixing properties
for the systems of this section that contain solute species. 

\begin{figure}[!ht]
 \begin{center}
\includegraphics[height=5.0cm,clip]{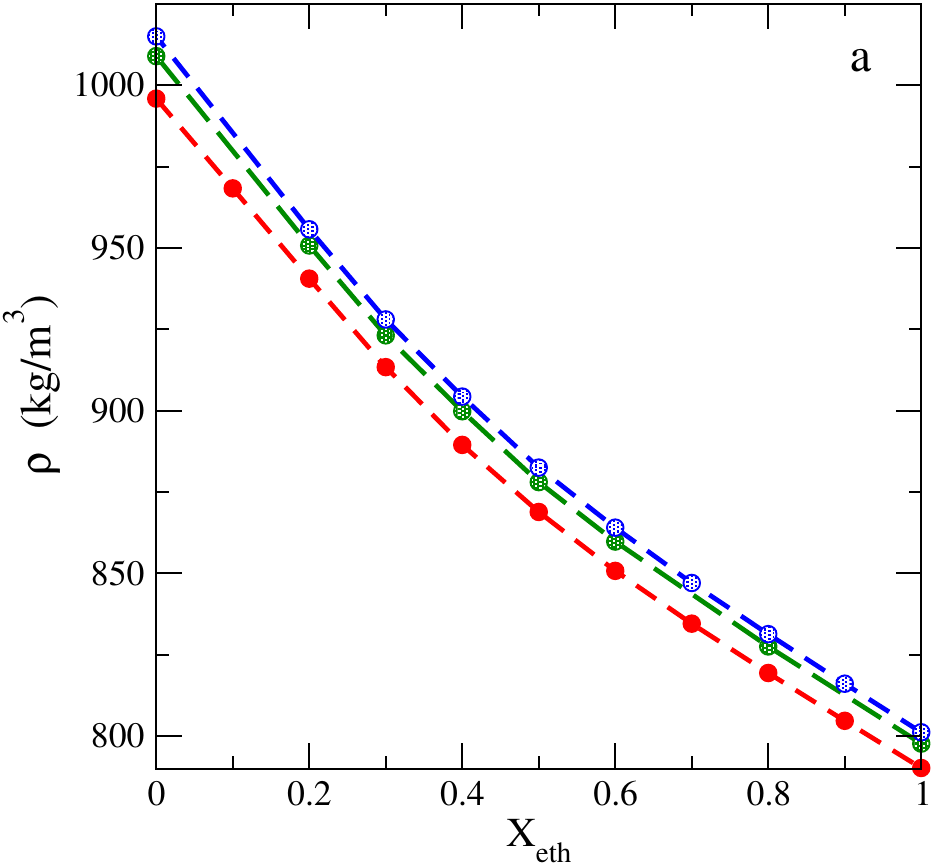}
\includegraphics[height=5.0cm,clip]{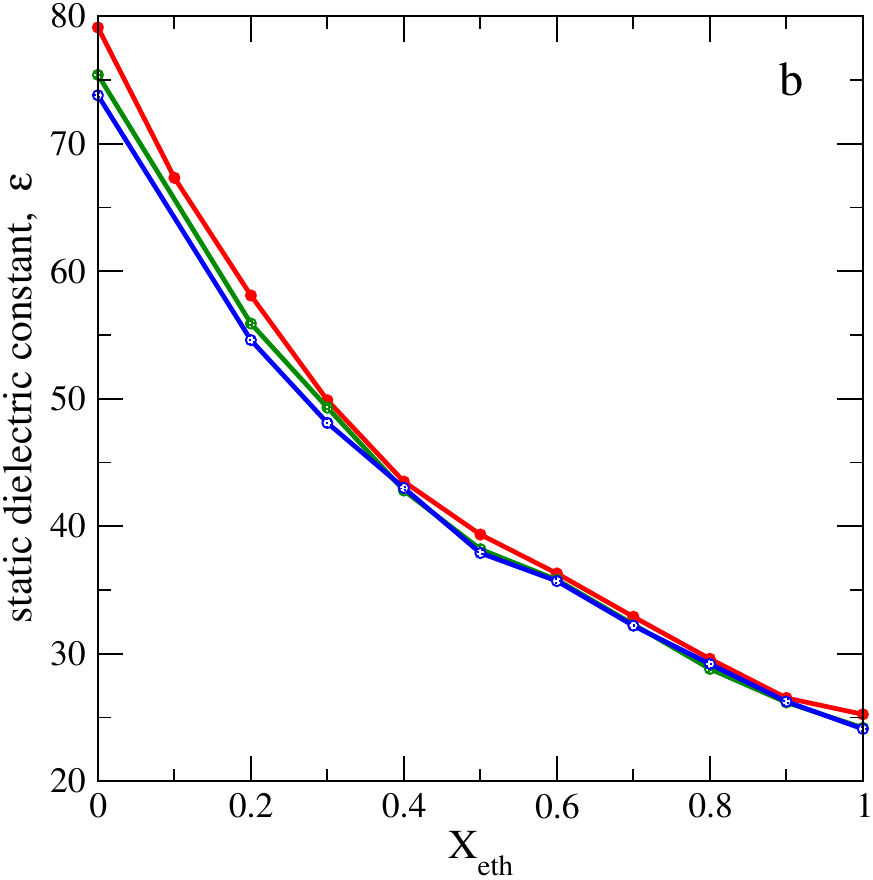}
\begin{caption}{(Colour online) Simulation results for the composition changes of density and of 
the static dielectric constant of curcumin solutions with ethanol--water solvent.
Red, green and blue symbols refer to the systems with $N_\mathrm{cur}=0$,
$N_\mathrm{cur}=8$ and $N_\mathrm{cur}=12$ curcumin molecules, respectively. 
\label{fig:cur_den}
}
\end{caption}
\end{center}
\end{figure}

According to our simulations, the substitution of a small amount of solvent molecules
by either $8$ or $12$ curcumin molecules (at a fixed total number of molecules,
$N_\mathrm{tot}$ = $3000$), i.e., the mole fraction of 
curcumin solutes is $X_\mathrm{cur} = 0$,  
$X_\mathrm{cur} \approx 0.0027$, and $X_\mathrm{cur} = 0.004$, respectively,
leads to a small increase of density of the solution
in the entire composition
interval, figure~\ref{fig:cur_den}a. 
Having in mind the absolute values of density, 
one observes that  in fact the increment of
density is  quite small. 

On the other hand, the presence of a small number  
of solutes, in comparison with the pure solvent as a reference, weakly affects the dielectric
constant. Small decrement of the dielectric constant, can be seen if the solvent
is predominantly composed of water molecules, i.e., in the water-rich composition interval.
If the solvent is characterized by the ethanol-rich composition, the dielectric constant
hardly differs from the values for pure solvent, figure~\ref{fig:cur_den}b.
Apparently, the decrement of $\varepsilon$ at small values of $X_\mathrm{eth}$ (or overwhelming
water content in the solvent) is due to hydrophobicity of curcumin species and their
possible aggregation into clusters. This issue is commented in the next subsection of this study.

\begin{figure}[!ht]
 \begin{center}
\includegraphics[height=5.0cm,clip]{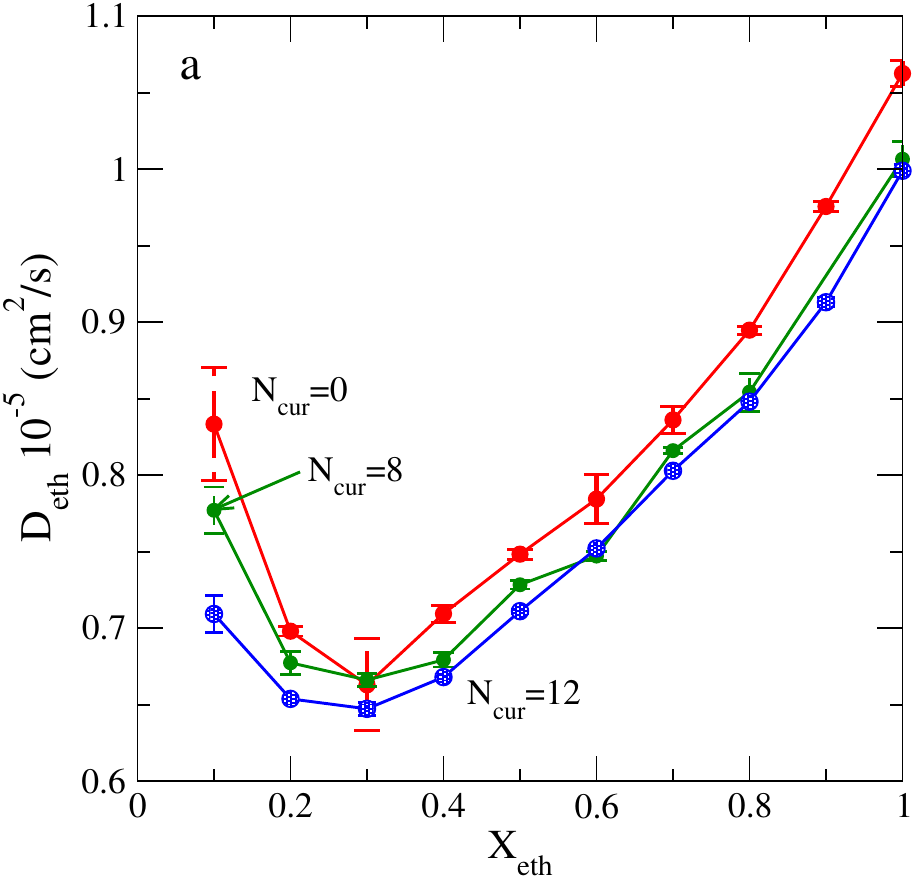}
\includegraphics[height=5.0cm,clip]{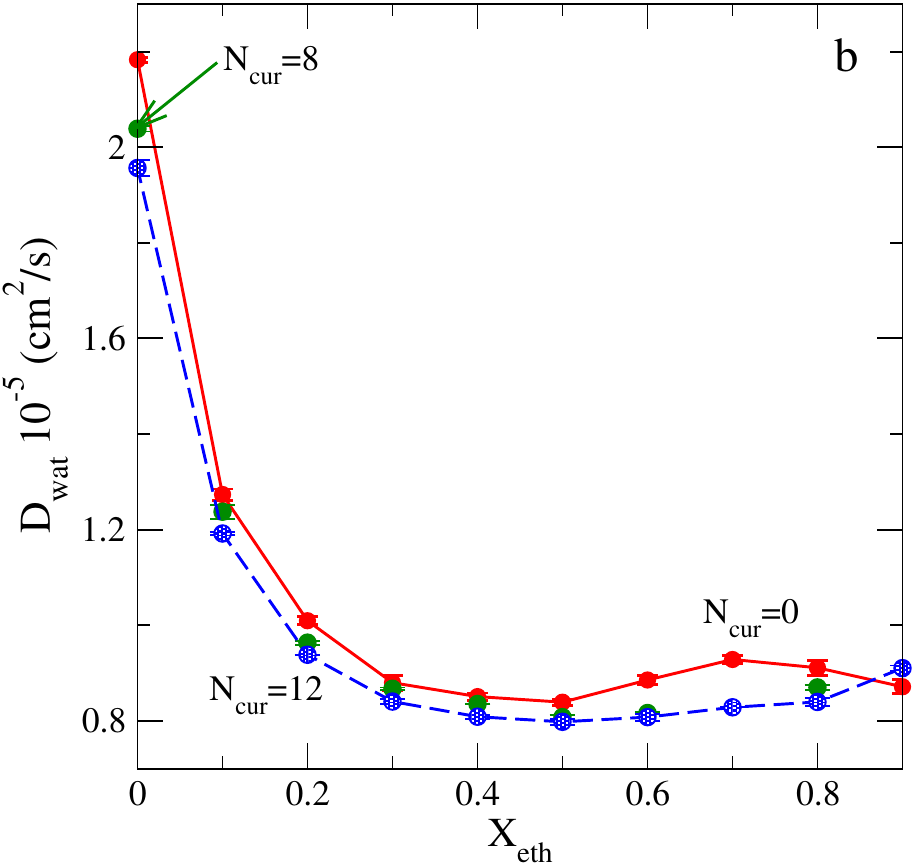}
\begin{caption}{(Colour online) Simulation results for the composition changes of self-diffusion coefficients
for curcumin solutions with ethanol--water solvent. The notation for lines and symbols is the same as in
figure~\ref{fig:cur_den}.
}
\label{fig:cur_dif}
\end{caption}
\end{center}
\end{figure}

The presence of a solute, even in a small amount, slightly affects the self-diffusion
coefficients of solvent species. This behavior is illustrated in two panels of
figure~\ref{fig:cur_dif}. Both self-diffusion coefficients, of ethanol, and that of water, decrease in
their absolute values in the entire composition interval. This behavior can be explained 
as follows.  In water-rich solvent, the self-diffusion coefficient of water, $D_\mathrm{wat}$, 
is much higher than that of ethanol $D_\mathrm{eth}$, figure~\ref{fig:cur_dif}a and figure~\ref{fig:cur_dif}b. 
Motion of alcohol species is apparently restricted by the hydrogen-bonded network of water molecules. 
By contrast, in ethanol-rich solvent, $D_\mathrm{wat}$ and $D_\mathrm{eth}$, are of the same magnitude, 
$D_\mathrm{eth}$ is slightly higher than $D_\mathrm{wat}$ at $X_\mathrm{eth} \approx 1$, 
cf. panels~a and b of figure~\ref{fig:cur_dif}. 
Thus,  hydrogen bonding of ethanol molecules hampers diffusion of water species. 
The curcumin molecules are much bigger in size and
mass than both kinds of solvent particles. Curcumin is practically insoluble in water. On the other
hand, curcumin is characterized by a small but finite solubility in ethanol and other simple 
alcohols. Thus, it is expected that curcumin species, either as separated molecules, or even
being clustered together, are preferentially solvated by ethanol molecules.
Thus, the primary effect of introducing a solute is slowing down the ethanol self-diffusion. 
Pronounced clustering 
of curcumin molecules in water and subsequent slow-down of their self-diffusion, cf. figure~14 in~\cite{Pat-2021}, leads to a slower diffusion of water molecules due to the presence of
this kind of obstacles.
Next, let us proceed to the description of spatial arrangement of curcumin solutes within these
solutions.

\subsection{Structural properties of dilute curcumin solutions with ethanol--water solvent}

From the literature cited in the introduction that refers to experimental and
computer simulation studies, it is well known that water solvent promotes hydrophobic association 
of curcumin molecules which leads to the formation of clusters. 
This phenomenon has been the subject of intensive research, see, e.g.,~\cite{Pat-2021}
and references therein. Exploration of clustering using computer simulations requires 
various quantitative descriptors. 
Previously, we proposed the geometric definition for a cluster, in certain similarity 
to the geometric definition of hydrogen bonds (in terms of distance criterion)~\cite{Pat-2021}.
Detailed justification of such a choice and of inter-particle distance parameter
was presented already in~\cite{Pat-2021}. In order to avoid an unnecessary repetition,
here we would like just to note that the procedure requires calculation of the
center of mass -- center of mass (COM-COM) radial distribution functions (rdfs) 
of curcumin species.

Thus, we begin this subsection by the description of our results
for the COM-COM rdf
and the corresponding COM-COM coordination 
numbers at various solvent compositions. The number of curcumin molecules 
is fixed at $N_\mathrm{cur} = 8$, i.e., the mole fraction of curcumin solutes is 
$X_\mathrm{cur}=N_\mathrm{cur}/N_\mathrm{tot} \approx 0.0027$.

\begin{figure}[!ht]
 \begin{center}
\includegraphics[height=7cm,clip]{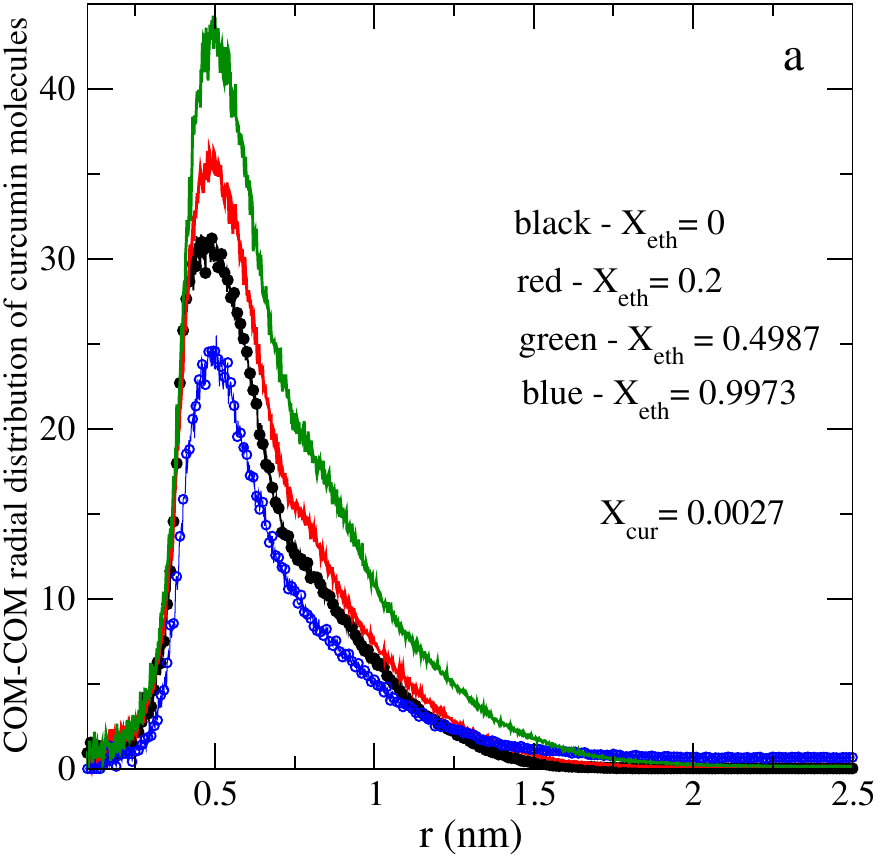}
\includegraphics[height=7cm,clip]{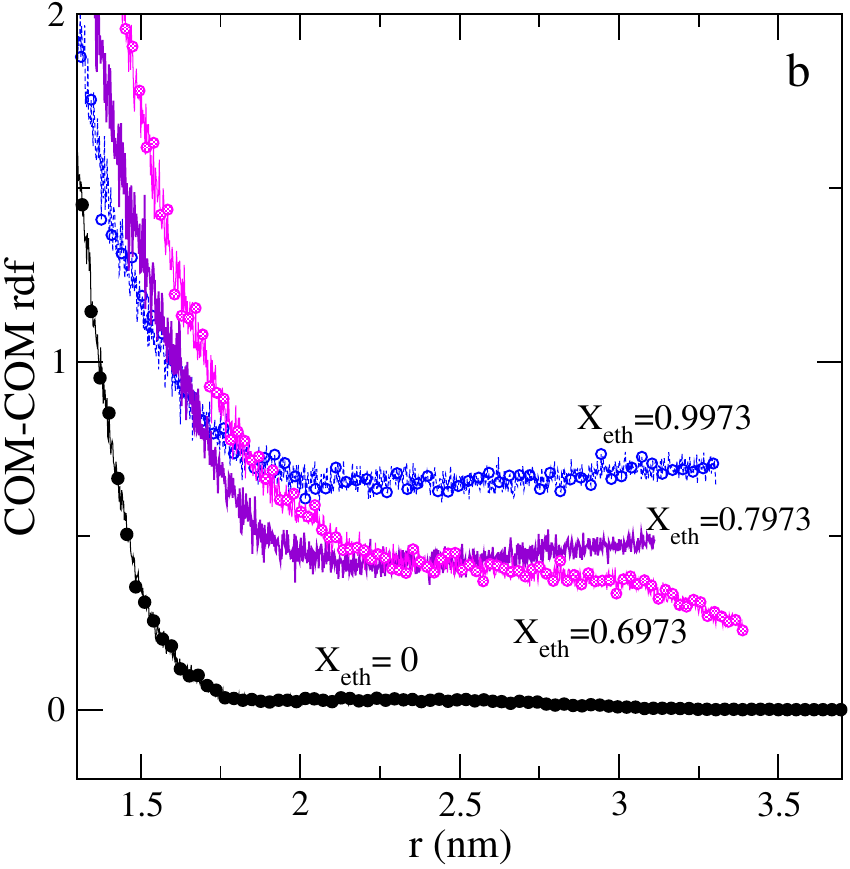}
\begin{caption}{(Colour online) Panel~a: Changes of the
COM-COM radial distribution of curcumin molecules in ethanol--water solvent
upon changing solvent composition ($N_\mathrm{cur}=8$, $X_\mathrm{cur} = 0.0027$).
Panel~b: Illustration of the behaviour of distribution of curcumin molecules
at their large separation.
}
\label{fig:rdf-CUR-CUR}
\end{caption}
\end{center}
\end{figure}

We observe that the height of the maximum of COM-COM rdf depends on the
content of ethanol in the solvent, figure~\ref{fig:rdf-CUR-CUR}a. 
Only a few curves are shown to make the figure readable.
The ``starting'', black curve corresponds to the distribution of curcumin particles 
in pure water, i.e., at $X_\mathrm{eth} = 0$.
The height of the maximum increases with increasing ethanol mole fraction until 
it reaches maximal height at equimolar composition, $X_\mathrm{eth} \approx 0.5$.
Next, the height of the COM-COM rdf maximum decreases upon further augmenting ethanol content
in the interval $X_\mathrm{eth} > 0.5$.
The blue curve describes the distribution of curcumin molecules in the limiting case 
of pure ethanol, $X_\mathrm{eth} \approx 0.9973$,  {i.e., for the solution at molar concentration $0.04535$~mol/L.}
One more observation concerns the width of the COM-COM radial 
distribution. The half-width of the COM-COM rdf is maximal at equimolar
composition $X_\mathrm{eth} \approx 0.5$, 
indicating most loosely packed structure of curcumin aggregates.
It is difficult to find a unique correspondence between these trends
of behavior of the COM-COM rdf 
with aggregation or disaggregation of curcumin molecules.
Moreover, the asymptotic behavior of the COM-COM rdf changes within 
the composition interval between $X_\mathrm{eth} \approx 0.8$ and
$X_\mathrm{eth} \approx 0.7$, as one can
see from the auxiliary figure, figure~\ref{fig:rdf-CUR-CUR}b. 
Apparently, in the interval $X_\mathrm{eth} < 0.7$  one should expect the prevailing
aggregation trends, whereas in the ethanol-rich region of composition, 
$ 0.9973 > X_\mathrm{eth} > 0.8$, one should expect to observe curcumin molecules
as monomer units in the solvent medium.
One more feature of the COM-COM rdfs is that the inclination of the 
descending part of all the curves changes at $r \approx 0.75$~nm. 
This behaviour is best pronounced in water-rich
solvents and easily identified in the entire interval $0 < X_\mathrm{eth} < 0.5$.
It is tempting to use this distance parameter for cluster definition.
All these features provide evidence of a pronounced aggregation of curcumin molecules,
if the solvent is in the interval from the equimolar composition up to water-rich solvent.

Interesting observations follow from the inspection of the behavior of the coordination numbers
upon changes of solvent composition. The COM-COM coordination number is defined as,
\begin{equation} 
  n_\mathrm{COM-COM}(r) = 4\piup(N_\mathrm{cur}/L^3) \int_0 ^r  g(R)  R^2 \rd R,
\end{equation}
where $L$ is the length of the edge of the simulation box and $g(r)$ denotes
the COM-COM radial distribution function.

\begin{figure}[!ht]
 \begin{center}
\includegraphics[height=5.5cm,clip]{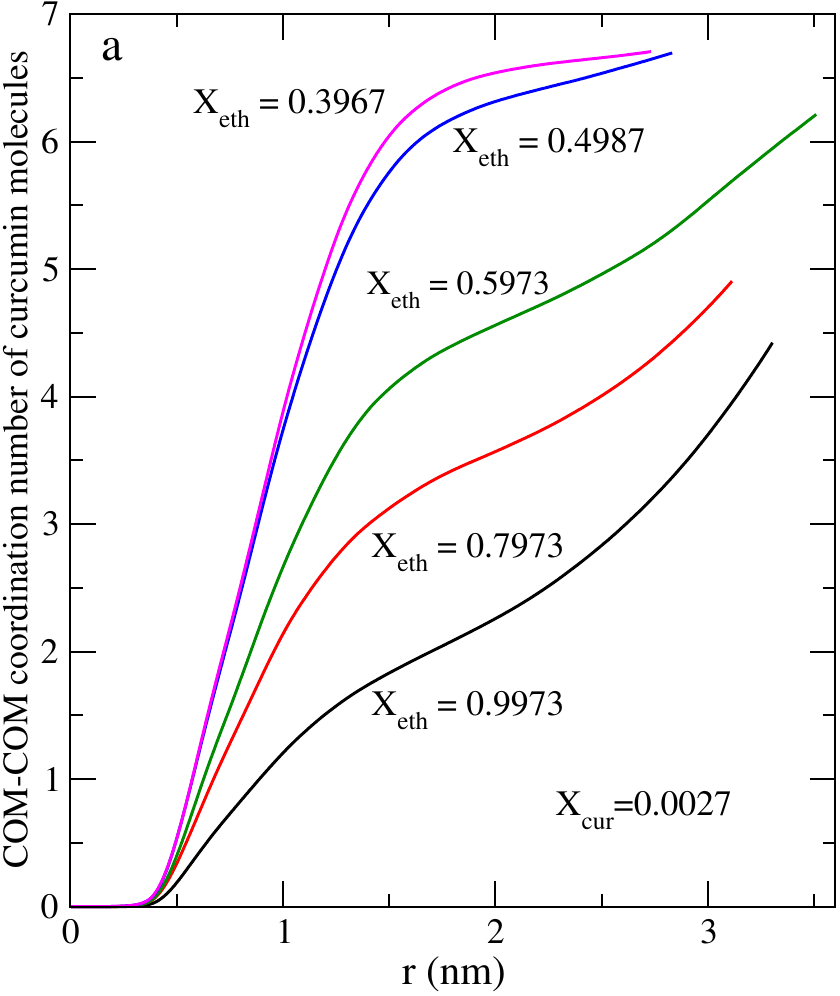}
\includegraphics[height=5.5cm,clip]{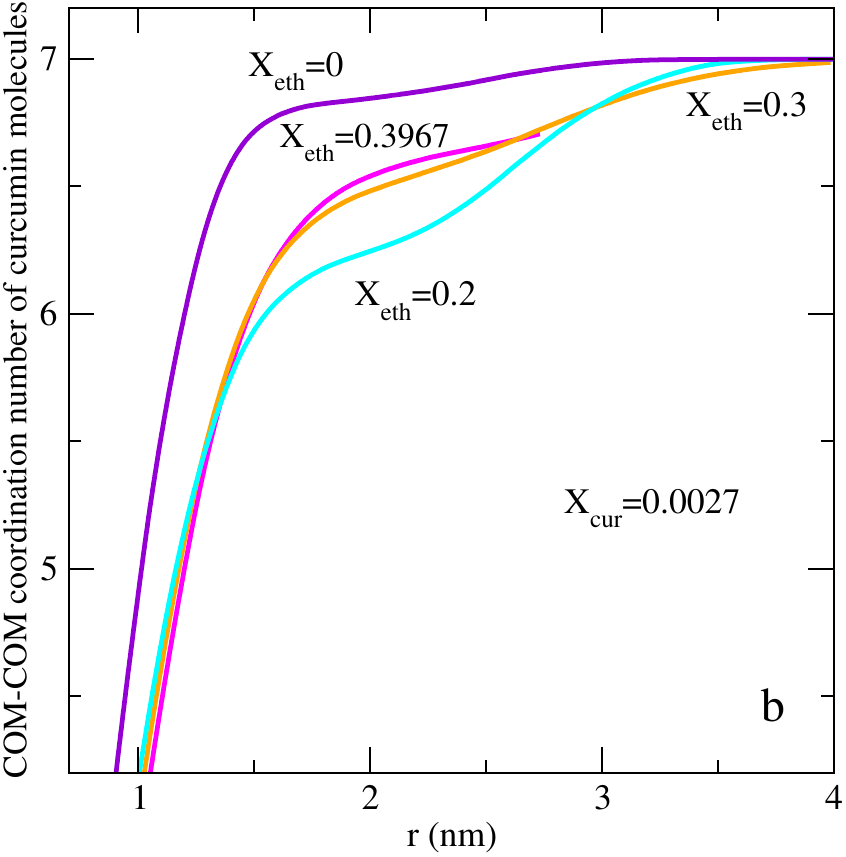}
\begin{caption}{(Colour online) Panels~a and b: Evolution of the COM-COM
coordination number upon changes of solvent composition ($N_\mathrm{cur}=8$, $X_\mathrm{cur} = 0.0027$).
}
\label{fig:nr-CUR-CUR}
\end{caption}
\end{center}
\end{figure}

From the inspection of the results in figure~\ref{fig:nr-CUR-CUR}a, one can see that the shape of the curves
qualitatively changes at equimolar solvent composition. In all cases in the 
interval
$X_\mathrm{eth} < 0.5$, the curves saturate to $N_\mathrm{cur} -1$, indicating 
aggregation of curcumin molecules, figure~\ref{fig:nr-CUR-CUR}b.  
Nothing peculiar is observed at compositions 
where the change of asymptotic behavior of the COM-COM rdf occurs, cf.~figure~\ref{fig:rdf-CUR-CUR}. 
The non-monotonous variation of the first COM-COM rdf maximum does not 
necessarily indicate a similar change in the extent of aggregation. The peak height 
describes local correlations at a particular distance, whereas the coordination number 
counts neighbours within a given distance. The coordination numbers therefore 
complement the RDFs in describing aggregation, as further illustrated by the 
cluster size distributions discussed below.

In addition, the formation of curcumin aggregates is reflected in changes in the spatial 
distributions of molecular fragments.
Following ~\cite{Pat-2021}, we calculated the left-ring--left-ring (LR--LR) and 
left-ring--right-ring (LR--RR) radial distribution functions of curcumin molecules 
and the corresponding running coordination numbers.
The LR--LR and LR--RR rdfs were calculated using \texttt{gmx~rdf} procedure, 
with each ring represented by the center of mass of the selected atom sites:
C6, C7 and C9 for LR, and C22, C24 and C25 for RR (see figure~\ref{fig:curc} below), 
respectively. 
Distances between these centers were evaluated under periodic boundary conditions.

\begin{figure}[!ht]
 \begin{center}
\includegraphics[height=6cm,clip]{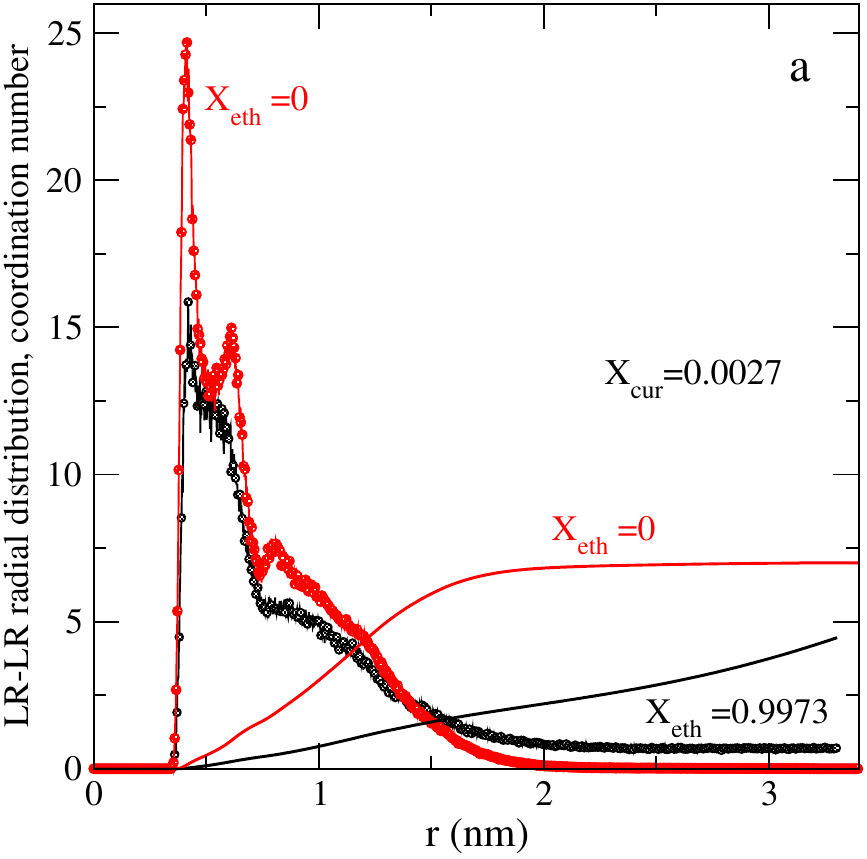}
\includegraphics[height=6cm,clip]{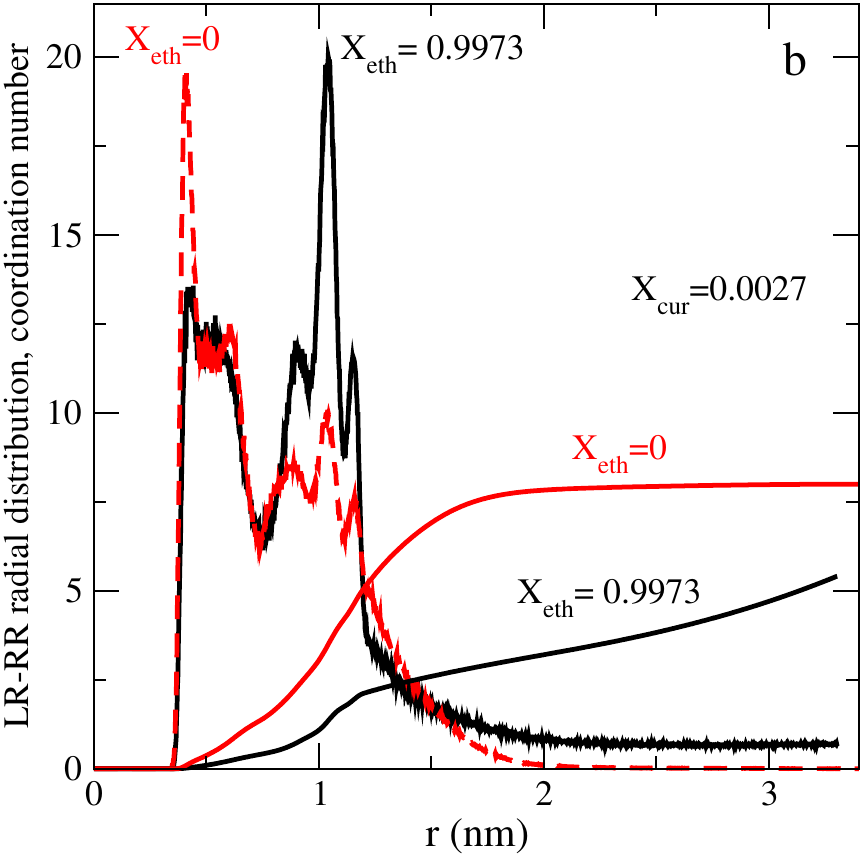}
\begin{caption}{(Colour online) Changes of the
radial distribution of the left rings (LR-LR) of curcumin molecules (panel~a) 
and of left-right (panel~b) rings (LR-RR) in ethanol and in water solvent. The
corresponding coordination numbers are shown as well.
\label{fig:ring-ring}
}
\end{caption}
\end{center}
\end{figure}

As seen in figure~\ref{fig:ring-ring}a, differences between ethanol
and water are pronounced both in the asymptotic behaviour of the
LR--LR radial distribution function and in the shape of the curves
describing the corresponding coordination numbers.
Similar trends are observed for the LR--RR radial distribution
function and the corresponding coordination numbers (figure~\ref{fig:ring-ring}b).
In general terms, the ring--ring distribution functions suggest that parallel alignment
of curcumin molecules is favoured over antiparallel alignment within
the aggregates formed in water. By contrast, in ethanol the curcumin molecules
are more dispersed and do not exhibit strong preference for a particular relative orientation.

Taking into account our previous investigation of clustering of curcumin molecules in
pure water, now we would like to characterize aggregation of solutes in
water--ethanol mixtures. Similarly to~\cite{Pat-2021}, we use geometric definition and count molecules separated by
the distance, $r < R_\mathrm{c} =0.75$~nm as belonging to a cluster. 
The entire trajectories from 
the simulations at different conditions are used to provide the quantitative estimates
applying \texttt{gmx~clustsize} facility of GROMACS software.

\begin{figure}[!ht]
\begin{center}
\includegraphics[height=5.5cm,clip]{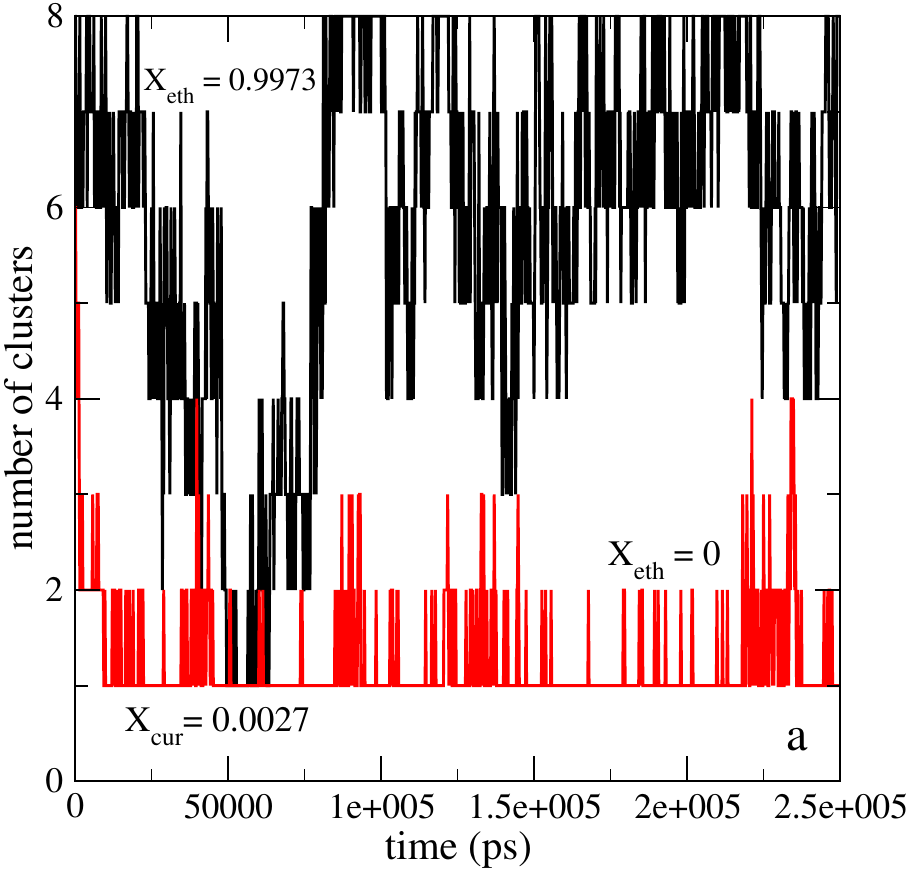}
\includegraphics[height=5.5cm,clip]{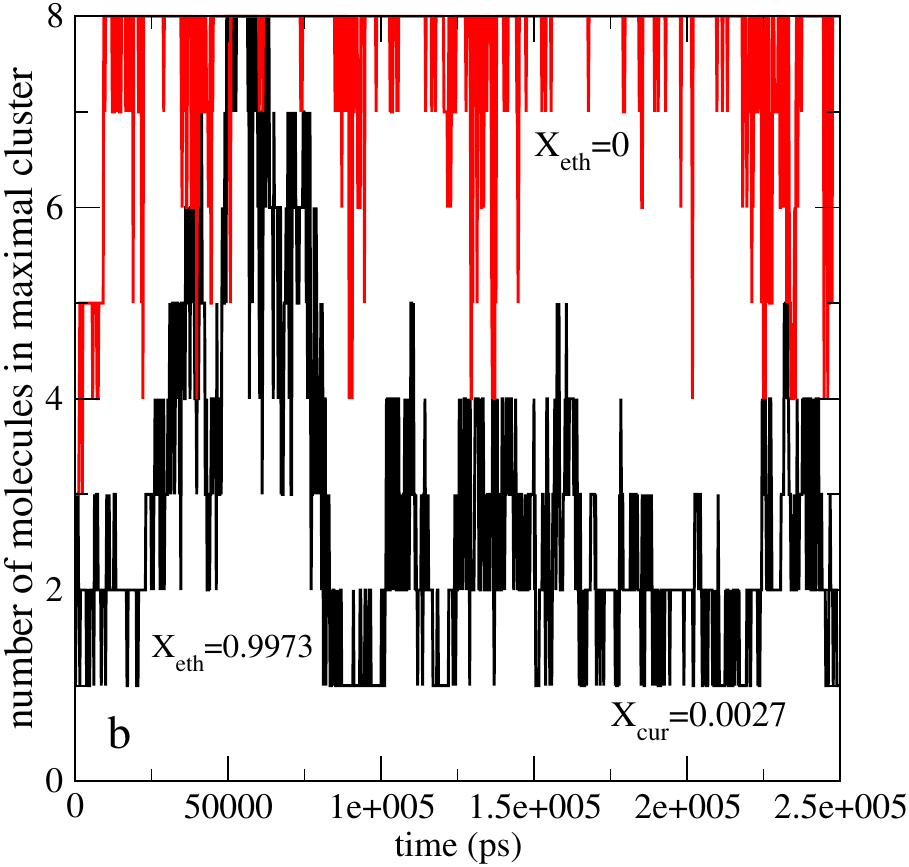}
\begin{caption}{(Colour online) Panels~a and b: Time evolution of the number of clusters
and of the number of curcumin molecules in the maximal cluster for
curcumin solution in pure ethanol and in pure water.
\label{fig:clust-evol}
}
\end{caption}
\end{center}
\end{figure}

According to our calculations, the number of clusters formed from $8$ curcumin molecules 
in pure water oscillates, with the most frequent number being just one or two, 
see figure~\ref{fig:clust-evol}a. Formation of three or four clusters is definitely a rare event.  
Much larger oscillations of the number of clusters
are observed if $8$ curcumin molecules are dissolved in ethanol. 
The formation of a single 
cluster is rare. At a first glance, the most frequent numbers are $8$, $7$, $6$ and $5$. Thus, the solute
molecules are dispersed in the alcohol solvent, figure~\ref{fig:clust-evol}a. 
In consequence of these numbers, the most probable number of molecules in the maximal cluster
of curcumin in water is $8$ or $7$, figure~\ref{fig:clust-evol}b. By contrast, if curcumin is dissolved in ethanol, 
the maximal cluster consists of $1$, $2$, $3$ or $4$ molecules most frequently, figure~\ref{fig:clust-evol}b.
A related solvent effect was reported in~\cite{Santos-2023} for the enol tautomer of curcumin. 
Adding ethanol to water reduced the stability of enol curcumin dimers, with the molecules 
approaching and separating during the simulations. This behaviour is qualitatively 
consistent with the tendency towards smaller aggregates and dispersed 
molecules as the ethanol content increases in our systems.

Besides these characteristics, one can explore histograms of cluster size distribution.
The histograms were constructed by accumulating the number $C_n(t_k)$ of clusters
containing $n$ curcumin molecules over the analyzed trajectory frames.
Monomers were counted as clusters of size one.
The accumulated counts were normalized as,
\begin{equation}
P(n)=\frac{\sum_{k=1}^{M} C_n(t_k)}
{\sum_{k=1}^{M}\sum_{m=1}^{N_{\rm cur}} C_m(t_k)},
\end{equation}
where $M$ is the number of analyzed frames.
Thus, $\sum_n P(n)=1$, and $P(n)$ represents the fraction of sampled clusters containing $n$ molecules.

\begin{figure}[!ht]
\begin{center}
\includegraphics[height=6.0cm,clip]{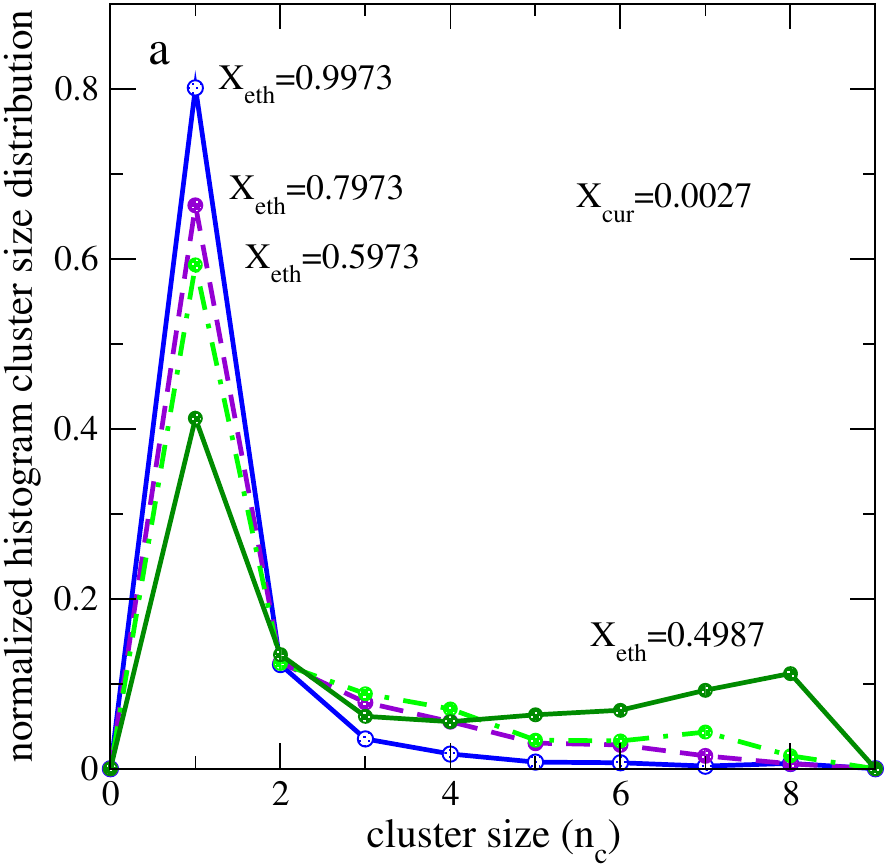}
\includegraphics[height=6.0cm,clip]{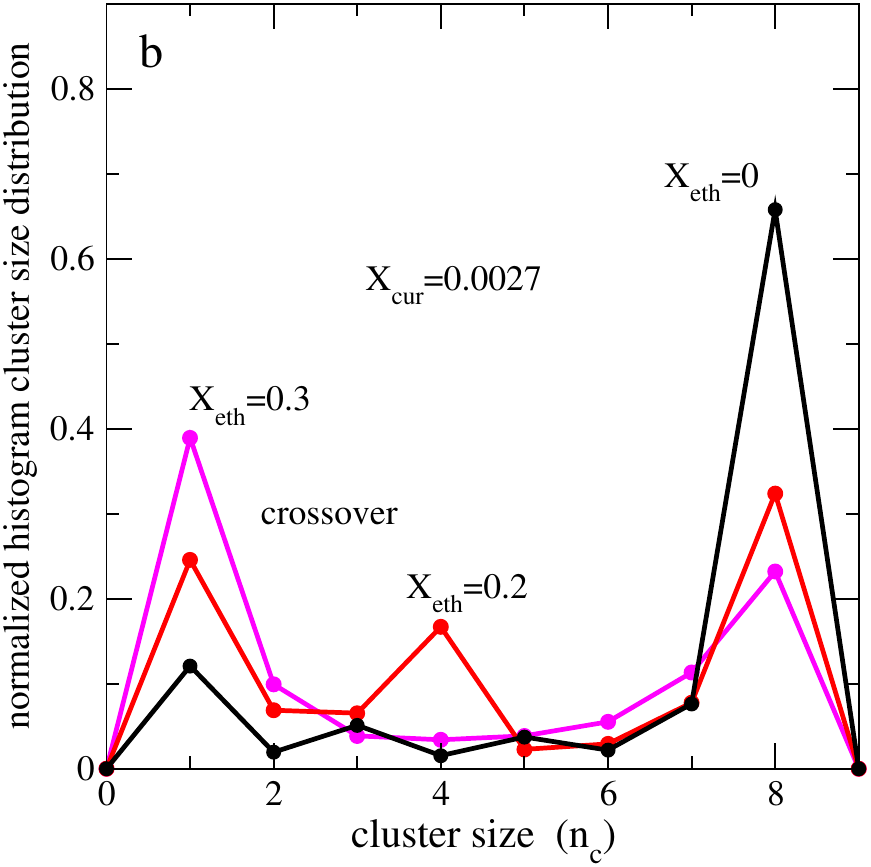}
\begin{caption}{(Colour online) Panels~a and b: Changes of the histogram of cluster
size distribution upon changes of composition of ethanol--water solvent
in the system with $N_\mathrm{cur} = 8$ curcumin molecules ($X_\mathrm{cur}=0.0027$).
In panel a, the blue, dashed magenta, dashed light green and solid dark green lines correspond to $X_\mathrm{eth} \approx 0.9973$, 
$X_\mathrm{eth} \approx 0.7973$, $X_\mathrm{eth} \approx 0.5973$, and $X_\mathrm{eth} \approx 0.4987$, respectively.
In panel b, the magenta, red, and black lines correspond to 
$X_\mathrm{eth} = 0.3$,  $X_\mathrm{eth} = 0.2$, and $X_\mathrm{eth} = 0$,
respectively.
}
\label{fig:clust-hist8}			
\end{caption}
\end{center}
\end{figure}

The 
resulting curves are plotted in figure~\ref{fig:clust-hist8}.  From panel~a, we learn that the dominating structure
of curcumin molecules is in the form of monomers, if the ethanol content is high, 
$1 > X_\mathrm{eth} > 0.6$. Still, a small amount of dimers is present, figure~\ref{fig:clust-hist8}a. 
At a smaller ethanol fraction,
$X_\mathrm{eth} \approx 0.5$, the histogram witnesses the appearance of 
clusters composed of $6$, $7$ and $8$
curcumin molecules, at the expense of a smaller number of monomer entities. Further decrease
of ethanol fraction down to $0.3$ and $0.2$, leads to almost equiprobable presence of monomer and 4-mers, 
the probability to observe 8-mers is slightly higher than for monomer and 4-mers, figure~\ref{fig:clust-hist8}b. 
If the solvent is pure water, 8-mers are very highly probable, whereas  clusters with
a smaller number of molecules are much less probable. 

\begin{figure}[!ht]
\begin{center}
\includegraphics[height=6.0cm,clip]{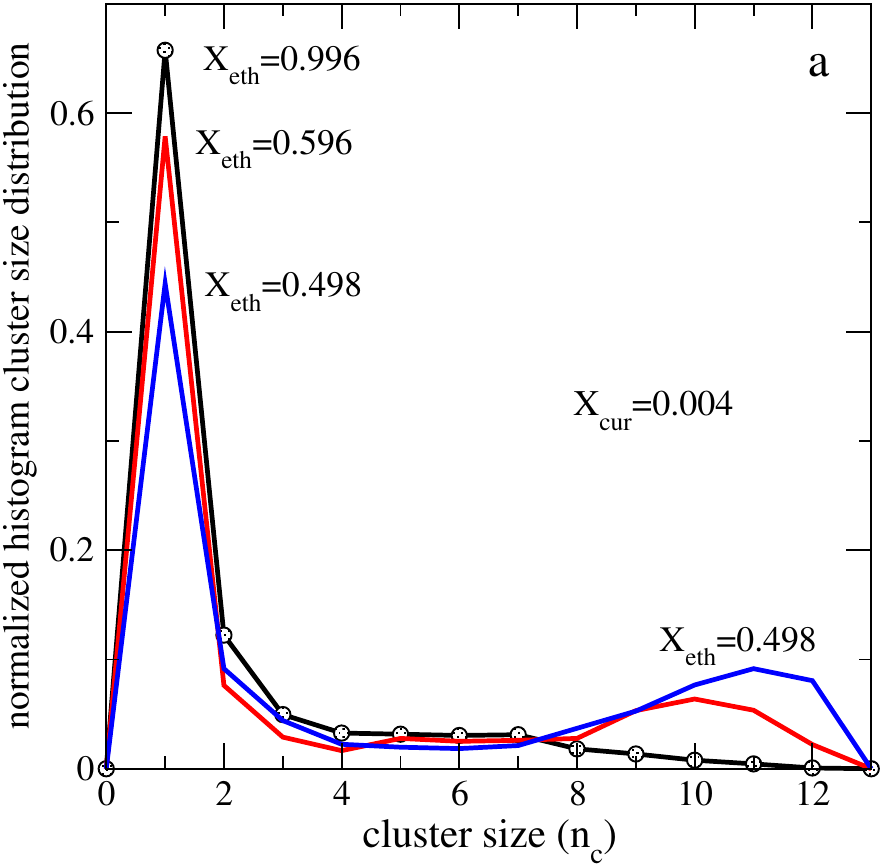}
\includegraphics[height=6.0cm,clip]{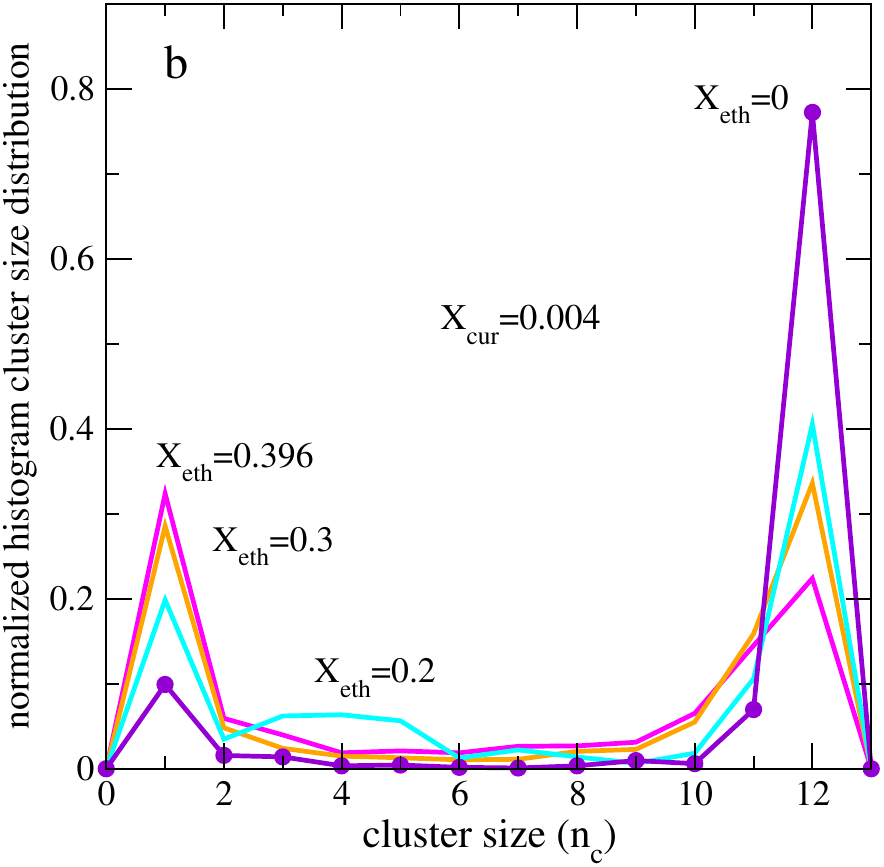}
\begin{caption}{(Colour online) Panels~a and b: Changes of the histogram of cluster
size distribution upon changes of composition of ethanol--water solvent
in the systems with $12$ curcumin molecules.
In panel a, the black, red, and blue lines correspond to $X_\mathrm{eth} \approx 0.996$,
$X_\mathrm{eth} \approx 0.596$, and $X_\mathrm{eth} \approx 0.498$,
respectively.
In panel b, the magenta, orange, cyan, and maroon lines correspond 
to $X_\mathrm{eth} \approx 0.396$,
$X_\mathrm{eth} = 0.3$, $X_\mathrm{eth} = 0.2$, and $X_\mathrm{eth} = 0$,
respectively.
}
\label{fig:clust-hist12}					
\end{caption}
\end{center}
\end{figure}

Very similar analysis of histograms was performed for the system with $12$ curcumin
molecules. The results are shown in two panels of figure~\ref{fig:clust-hist12}. In pure ethanol solvent, monomers
are the prevailing form of curcumin molecules distribution, figure~\ref{fig:clust-hist12}a. At a smaller ethanol fraction,
$X_\mathrm{eth} \approx 0.6$, the clusters with $10$ and $11$ molecules can be found. At even smaller
ethanol content, $X_\mathrm{eth} \approx 0.5$, the probability to find clusters with $11$ and $12$
molecules is larger than the probability to find intermediate  size clusters. Still,
the monomer fraction  prevails over all others, figure~\ref{fig:clust-hist12}a. A crossover between probabilities
to find monomers and 12-mers occurs in the interval $0.4 > X_\mathrm{eth} > 0.3$, figure~\ref{fig:clust-hist12}b.  
At yet smaller $X_\mathrm{eth}$, i.e., in water-rich solvents, the 12-mers are the dominating form of clusters. 

\begin{figure}[!ht]
	\begin{center}
		\includegraphics[height=6.0cm,clip]{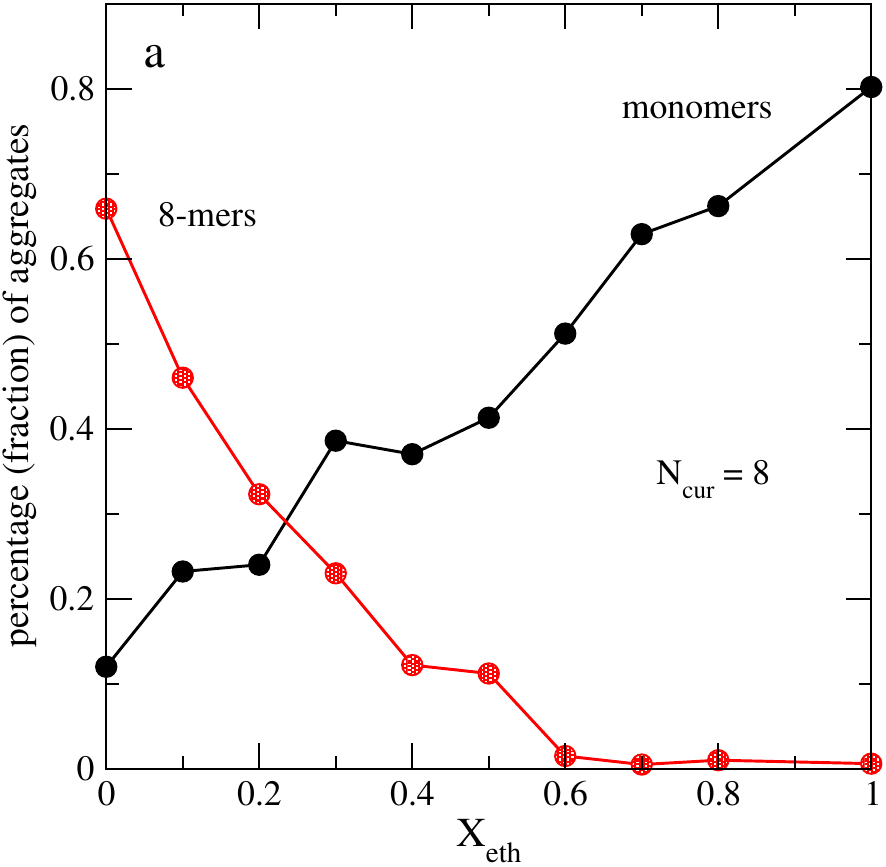}
		\includegraphics[height=6.0cm,clip]{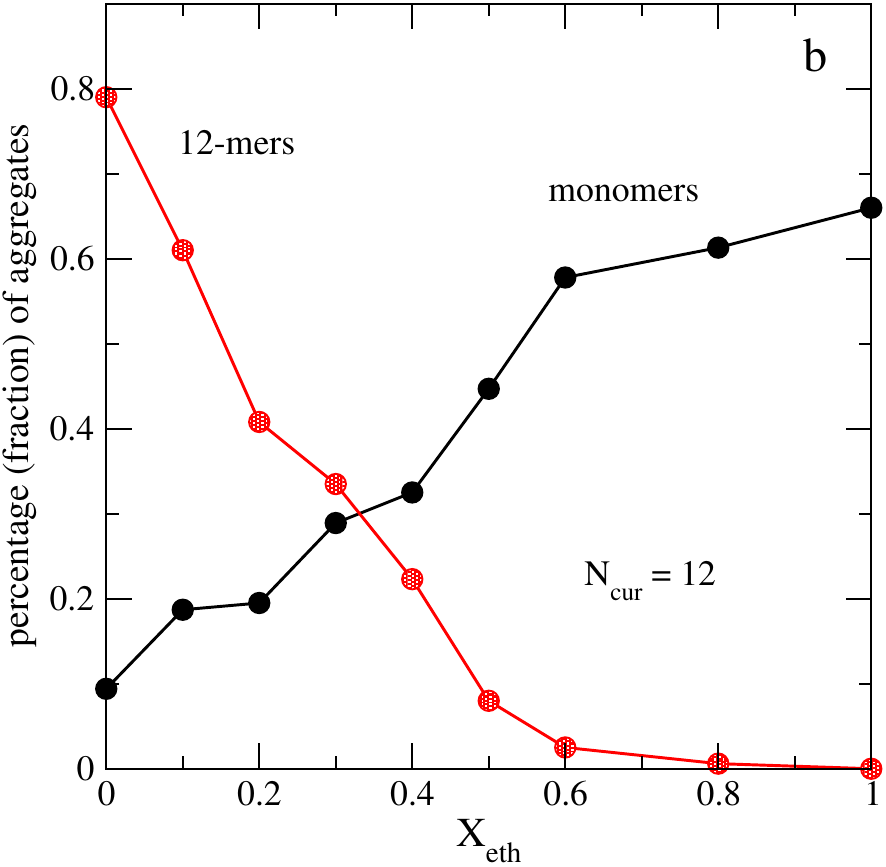}
		\begin{caption}{(Colour online) Fractions of monomers and of 
				8-mers and 12-mers upon changes of solvent composition, panels~a and b, respectively.
			}
		\label{fig:cwap}
		\end{caption}
	\end{center}
\end{figure}

Using these results, we construct the dependence of probability to find monomers and
large clusters, 8-mers and 12-mers, in figure~\ref{fig:cwap}a and figure~\ref{fig:cwap}b, respectively.
The crossover between the probabilities to find monomers and large clusters in the system
with $8$ curcumin molecules occurs at $X_\mathrm{eth} \approx 0.23$.  On the other hand, this
crossover for the system with $12$ curcumin molecules occurs at a higher
ethanol fraction, $X_\mathrm{eth} \approx 0.33$, figure~\ref{fig:cwap}b. It is of interest to note one
important difference between the behavior of curves in panels~a and b of figure~\ref{fig:cwap}.
In the system with a lower curcumin concentration, $N_\mathrm{cur} = 8$, the fraction of monomers
steadily decreases in ethanol-rich region upon decreasing ethanol amount in the solvent.
The fraction of 8-mers remains negligible within this composition interval. According to
the histograms shown in figure~\ref{fig:clust-hist8}a, the fraction of dimers remains practically constant
whereas the fractions of trimers and 4-mers slightly increase. Thus, the increasing amount of water
promotes the formation of small clusters. However, at $X_\mathrm{eth} < 0.6$, the fraction of 8-mers
substantially increases upon decreasing the ethanol content in the solvent.
Thus, the crossover between the monomer and largest-cluster curves characterizes a 
redistribution among already existing aggregates of different sizes, 
rather than the first appearance of aggregation. Small aggregates are present even 
in ethanol-rich mixtures, before larger clusters become prevalent.

In the system with a slightly higher curcumin concentration, $N_\mathrm{cur} = 12$, the fractions
of monomers and of 12-mers both do not change much in the interval of a high ethanol percentage,
i.e., in the region $1 > X_\mathrm{eth} > 0.6$. This behavior is very similar to the experimental
trends shown in figure~3c of~\cite{freitas}. The change of behavior of both curves, black and red
in figure~\ref{fig:cwap}b at $X_\mathrm{eth} \approx 0.6$, is in a qualitative similarity with experimental observations
in figure~3c of~\cite{freitas}. These authors attributed this kind of inflection composition 
to the so-called critical water aggregation percentage (CWAP) using interpretation of absorption
spectra and fluorescence emission of curcumin solutions. Next, at a lower ethanol content in the
solvent, they observed a crossover between the monomer fraction and the predominantly self-aggregated
curcumin species. It is worth mentioning that the interpretation of absorption spectra 
on composition required  resorting to the keto-enol balance of curcumin molecules. Our simulation data
for a simple model of the enol form of curcumin molecule, predict the crossover composition at
$X_\mathrm{eth} \approx 0.3$, figure~\ref{fig:cwap}b, i.e., at a lower $X_\mathrm{eth}$ than attributed to CWAP.
The similarity of simulation predictions in figure~\ref{fig:cwap}b and in figure~3c of~\cite{freitas} is
remarkable.

Therefore, our atomistic computer simulations associate the experimentally
observed crossover between two features of curcumin clustering, governed  
by composition of the water--ethanol mixture and resulting different level of solvent hydrophobicity.

\section{On the structure of solvation shells of curcumin molecules}

The properties discussed above do not permit us to get insights into
the structure and composition of the solvation shell of curcumin monomers, nor can we get insights about solvation of curcumin clusters. According to the curves
describing the COM-COM radial distribution and of LR-LR and LR-RR distributions,
the curcumin clusters seem to be loosely packed. Thus, we have undertaken calculations of
various site-site distribution functions and performed their analyses.

\begin{figure}[!ht]
 \begin{center}
\includegraphics[width=0.45\textwidth,angle=0,clip=true]{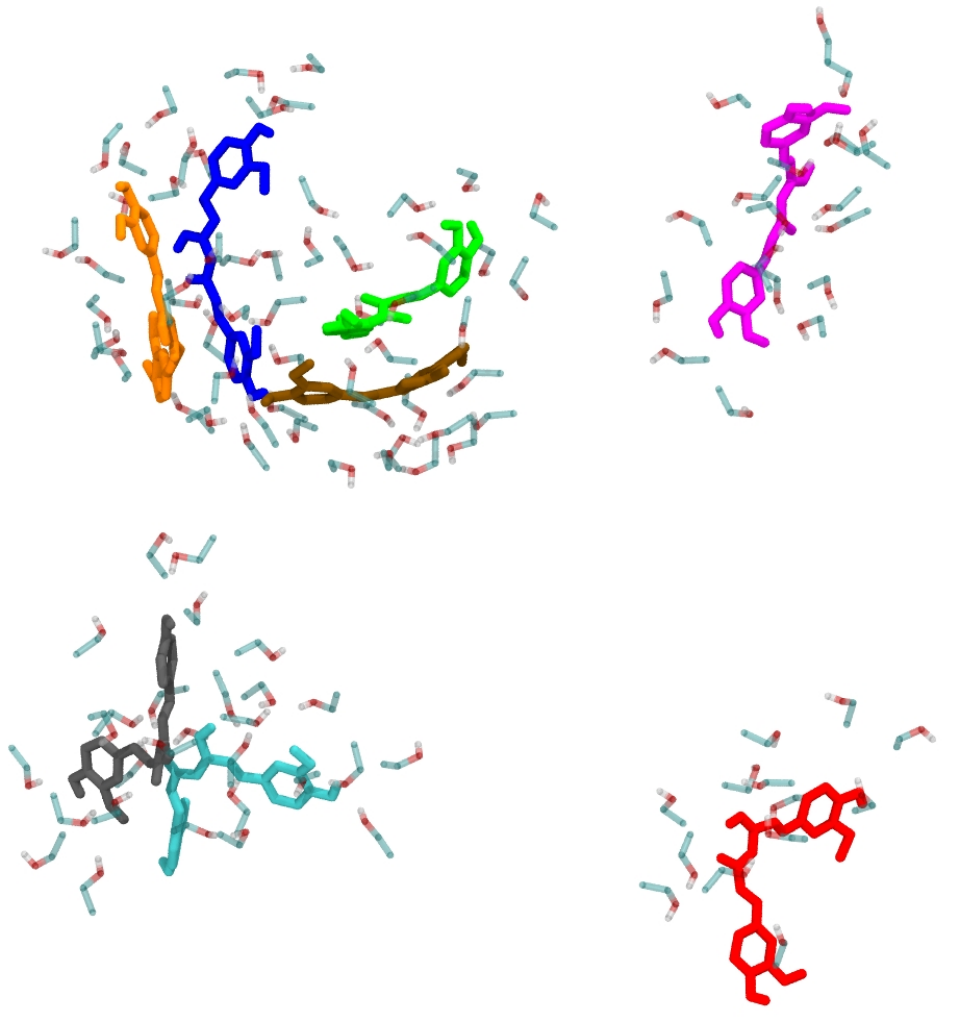}
\begin{caption}{(Colour online) Snapshot of the final configuration of $8$ curcumin molecules 
in the simulation box at $X_\mathrm{eth} =1$ (pure ethanol solvent).
}
\label{fig:snap8-eth}
\end{caption}
\end{center}
\end{figure}

\begin{figure}[!ht]
 \begin{center}
\includegraphics[width=0.4\textwidth,angle=0,clip=true]{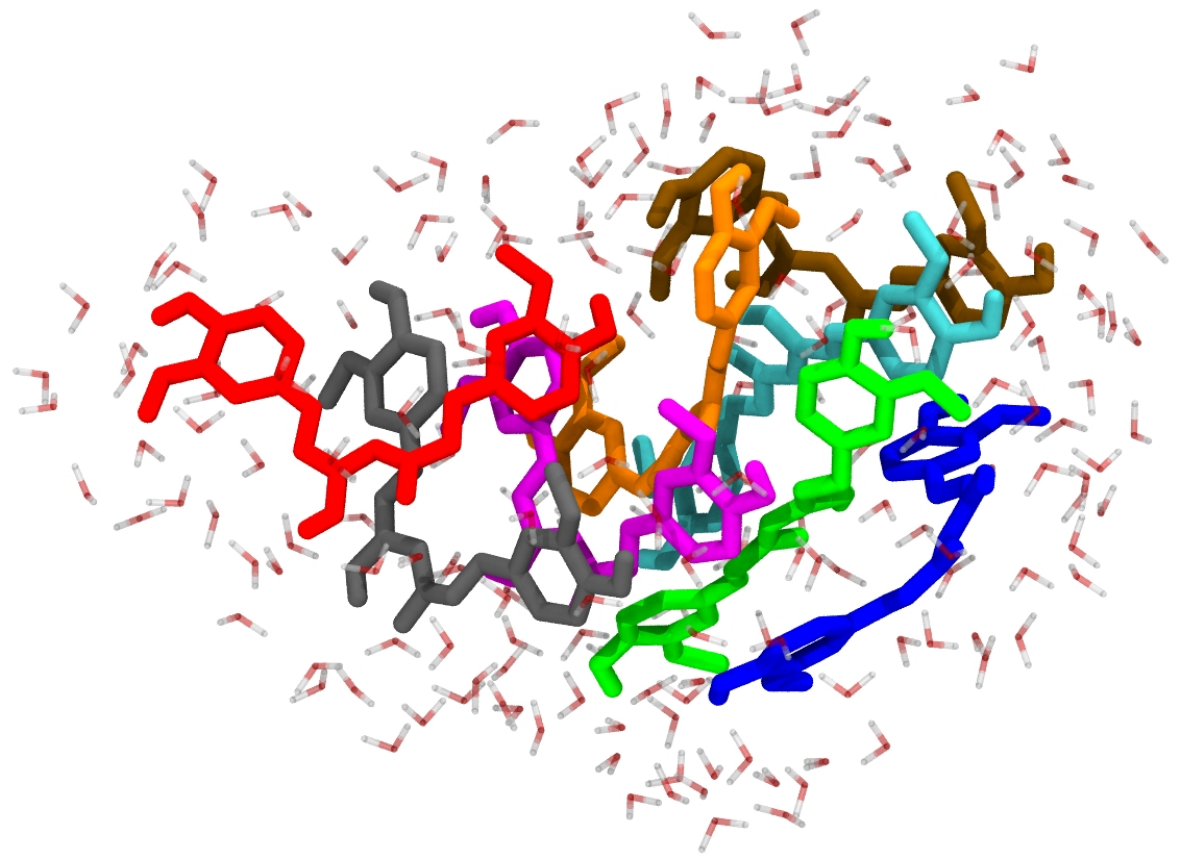}
\begin{caption}{(Colour online) Snapshot of the final configuration of $8$ curcumin molecules 
in the simulation box at $X_\mathrm{eth} =0$ (pure water solvent).
}
\label{fig:snap8-wat}
\end{caption}
\end{center}
\end{figure}

We start from inspecting snapshots of the configuration of curcumin molecules
in pure ethanol and in pure water (for the system with $8$ curcumin molecules) 
for better visualization. They are shown in figure~\ref{fig:snap8-eth} and figure~\ref{fig:snap8-wat}, respectively.
The solvent molecules surrounding curcumin particles are plotted there as well.
 {These configurations are representative of the typical behaviour of the systems, as follows from the time evolution of the cluster characteristics in figure~\ref{fig:clust-evol} and from the cluster size distributions in figure~\ref{fig:clust-hist8}.}

Interestingly, in the case of ethanol solvent, we can interpret the observed configuration
as three dimers and two monomers, figure~\ref{fig:snap8-eth}. The monomers apparently 
are solvated by ethanol 
molecules whereas the dimer-type configurations of the curcumin solute molecules, according to the
COM-COM distance criterion, show not very tightly ``bonded'' particles.

In the case of a cluster of $8$ curcumin molecules in water (figure~\ref{fig:snap8-wat}), 
again we observe that
the cluster is loosely packed, i.e., apparently there is enough space for water molecules 
to permeate the cluster. However, due to hydrophobicity of curcumin molecules the ``inner core''
of the cluster remains practically empty.
In both solvents, figure~\ref{fig:snap8-eth} and figure~\ref{fig:snap8-wat}, the energetic affinity of
solvent molecules to the solutes, besides the entropic effect, 
should influence the resulting structures. It would be of interest to explore this issue 
more in detail by considering other alcohols as solvent species mixed with water
and complement trends investigated in~\cite{Pat-2021}.

\begin{figure}[!ht]
\begin{center}
\includegraphics[width=0.5\textwidth,angle=0,clip=true]{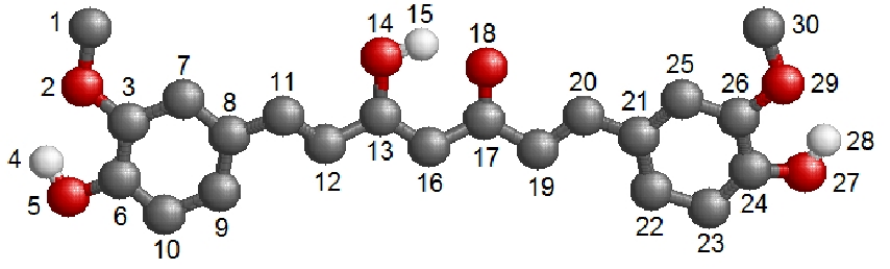}
\caption{\label{fig:curc} (Colour online) Scheme for the united-atom
curcumin model with sites numbering. Carbon groups are shown as dark gray spheres,
oxygens --- as red spheres, hydrogens --- as small light-gray spheres.}
\end{center}
\end{figure}

In order to interpret figures for the site-site solvent--solute
distributions and nomenclature, the ``ball-and-stick'' schematic representation 
of curcumin molecule is given in figure~\ref{fig:curc} 
(we used it already in~\cite{Ilny-2016,Pat-2017,Pat-2021}). 

In the following figure~\ref{fig:rdf-ring-group}, we make comparison of the ``cross'' distribution functions
between atoms belonging to OH (O5-H4) group of curcumin molecule and of atoms of the
OH (O and H) group of ethanol (panel~a). 

\begin{figure}[!ht]
 \begin{center}
\includegraphics[height=5.7cm,clip]{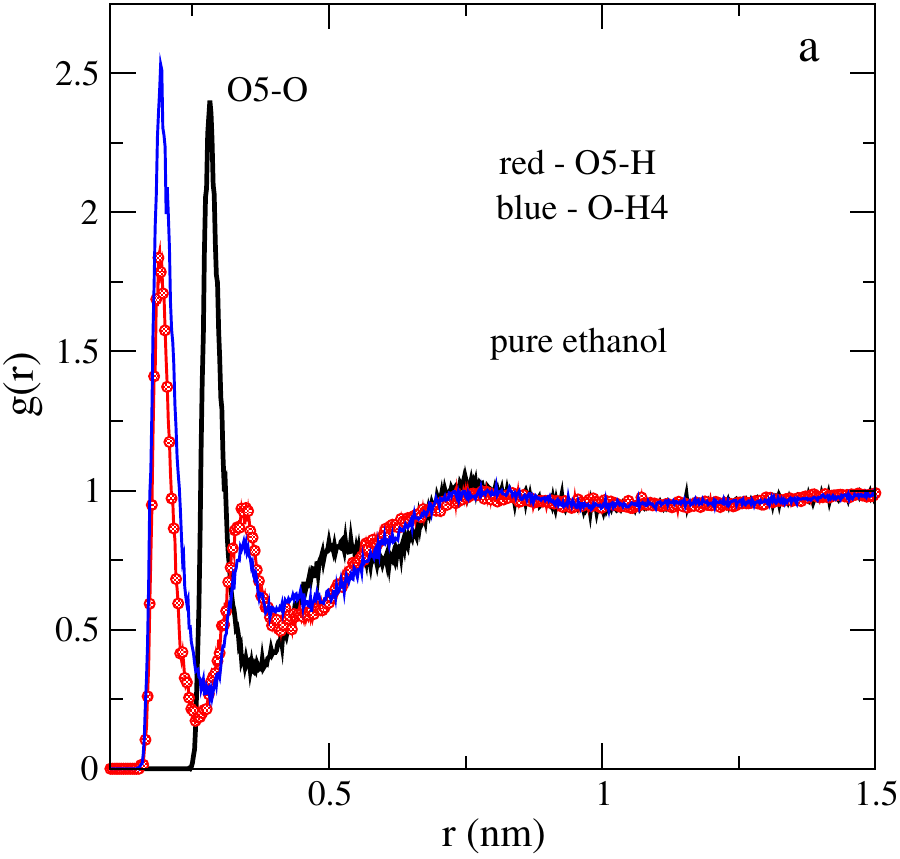}
\includegraphics[height=5.7cm,clip]{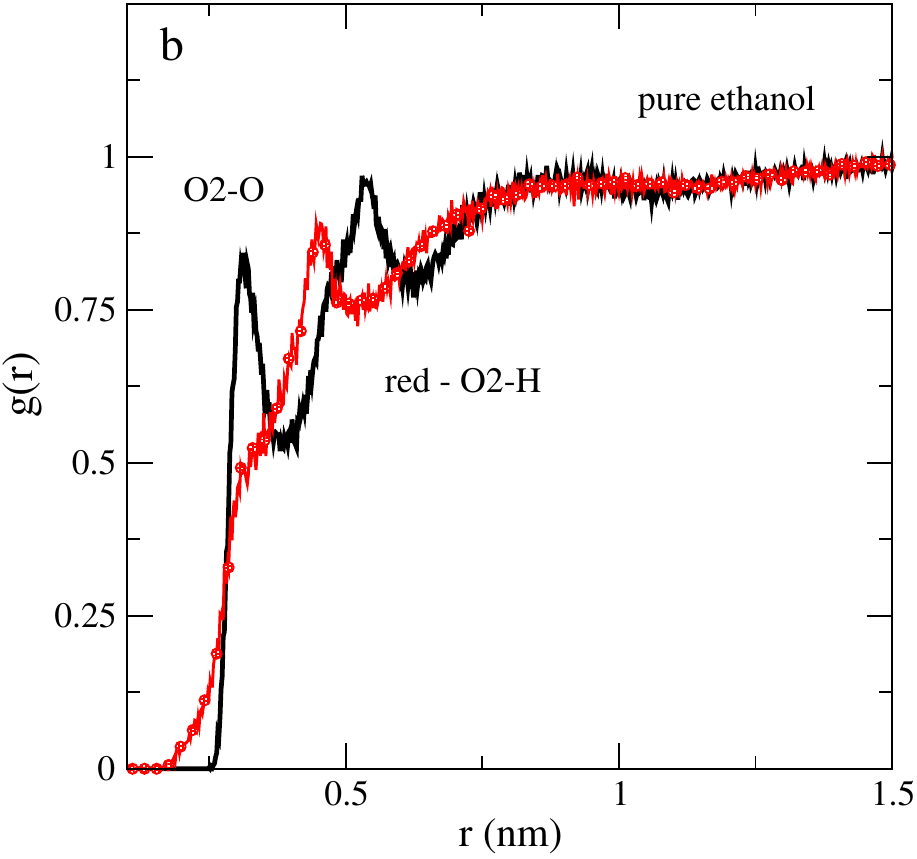}\\
\includegraphics[height=5.7cm,clip]{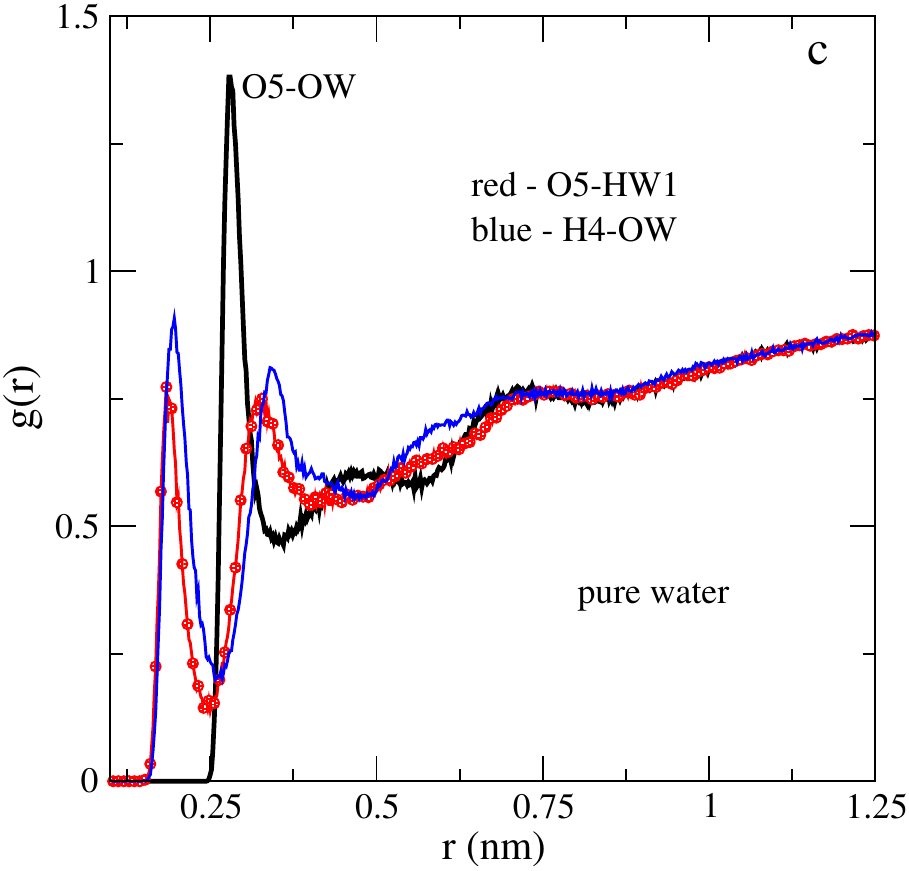}
\includegraphics[height=5.7cm,clip]{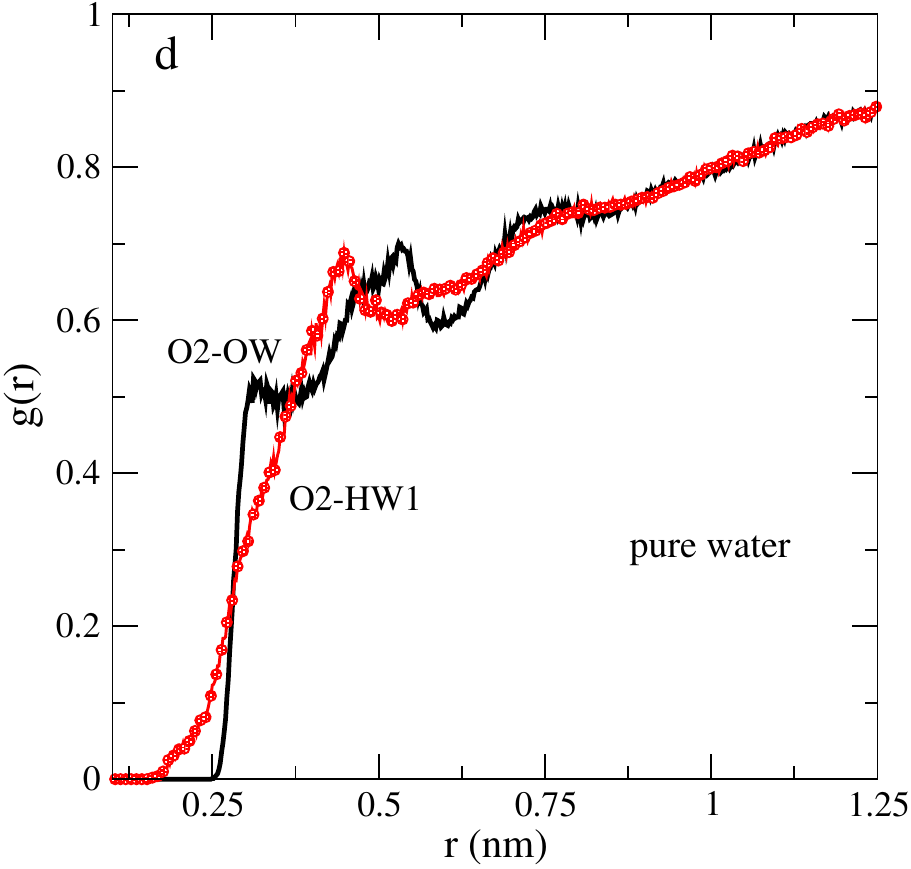}
\begin{caption}{(Colour online) Panels~a and b: Site-site pair distribution functions between sites
belonging to ethanol and peripheral hydroxy or methoxy group of curcumin molecules 
in the pure ethanol solvent ($X_\mathrm{eth} \approx 0.9973$, $X_\mathrm{cur} \approx 0.0027$).
Panels~c and d: The same as in panels~a and b but for curcumin molecules in the 
pure water solvent ($X_\mathrm{eth} = 0$).
}
\label{fig:rdf-ring-group}
\end{caption}
\end{center}
\end{figure}

Panel~b of figure~\ref{fig:rdf-ring-group} describes distribution of the ethanol OH (O and H atoms)
group around O2 oxygen atom. The curcumin molecules ($N_\mathrm{cur} = 8$) 
in this system are immersed in pure ethanol solvent. 
The O5-H4 group is a periphery fragment of curcumin
molecule, both atoms are located quite far from the center of mass. From panel~a  of figure~\ref{fig:rdf-ring-group},
we learn that there is a strong affinity between this fragment and the OH group of
ethanol species. The height of each distribution function shown in figure~\ref{fig:rdf-ring-group}a is big.
Thus, there is a well pronounced solvation shell of the solvent around the ``external''
part of curcumin molecule. The second solvation shell is weakly pronounced, despite
the oscillatory structure, the distribution functions tend to unity fast 
and reflect the uniformity of the solvent medium  at a distance larger than $1$~nm, 
approximately.

In panel~c of figure~\ref{fig:rdf-ring-group}, we show similar distribution functions for the same system
($N_\mathrm{cur} = 8$) but in pure water solvent. They describe correlation between the OH 
(OW and HW1 atoms) group of water molecules around the O5-H4 group of curcumin. 
The first maximum of each of three functions
shown in this panel is much lower compared to the ethanol solvent in figure~\ref{fig:rdf-ring-group}a. 
Hence, the solvation of the periphery fragment of curcumin in water is much less pronounced. 
Moreover, due to the cluster structure of curcumins in water, the distribution functions 
in figure~\ref{fig:rdf-ring-group}c reach unity at a much larger distance than the similar functions in figure~\ref{fig:rdf-ring-group}a.  
Very similar comments concern the distribution functions that involve the periphery site O2 
interacting with ethanol and water species, cf. figures~\ref{fig:rdf-ring-group}b and \ref{fig:rdf-ring-group}d. However, the height
of the maxima of the functions O2-O and O2-H is much lower in figures~\ref{fig:rdf-ring-group}b and \ref{fig:rdf-ring-group}d, compared to the
plots in figures~\ref{fig:rdf-ring-group}a and \ref{fig:rdf-ring-group}c. This behavior witnesses the effect of CH3 carbon group,
cf. figure~\ref{fig:curc}, on the approach of solvent species to the O2 atom.

\begin{figure}[!ht]
 \begin{center}
\includegraphics[height=6.0cm,clip]{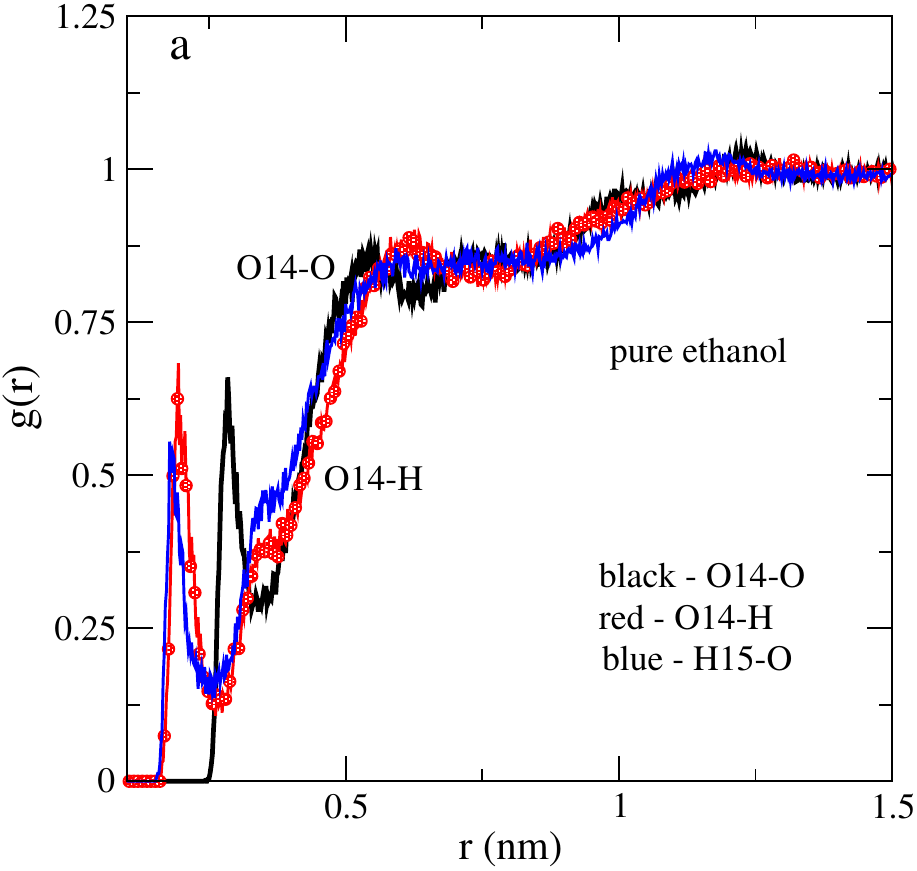}
\includegraphics[height=6.0cm,clip]{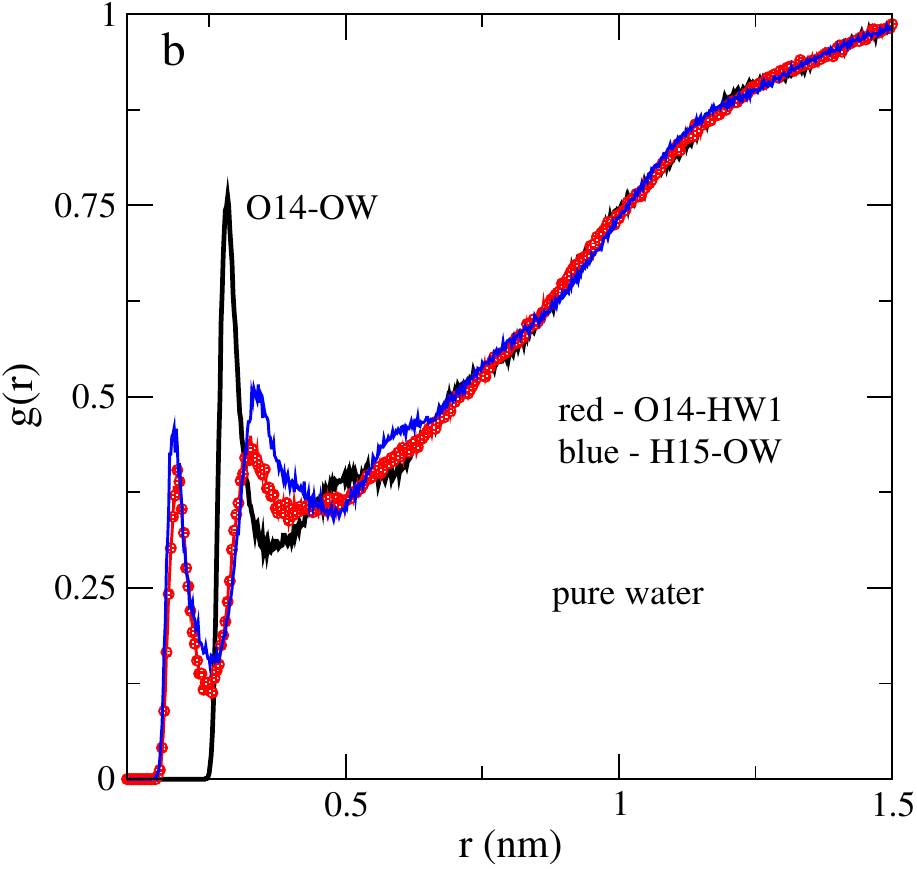}
\begin{caption}{(Colour online) Site-site pair distribution functions between solvent sites 
and sites of the enol group of curcumin molecules 
in pure ethanol, $X_\mathrm{eth} \approx 0.9973$, $X_\mathrm{cur} \approx 0.0027$ (panel~a), 
and pure water, $X_\mathrm{eth} = 0$ (panel~b).
}
\label{fig:rdf-enol-group}
\end{caption}
\end{center}
\end{figure}

Now, we turn our attention to the distribution functions involving O14-H15 of curcumin
molecules and solvent species, ethanol (O, H) and water (OW, HW1), figure~\ref{fig:rdf-enol-group}. 
From the analyses of curves shown
in panels~a and b of this figure~\ref{fig:rdf-enol-group}, we conclude that this central fragment of curcumin particles
is  ``desolvated'', both in ethanol and in water, witnessed by the shape $g_\mathrm{ij}(r)$. All
the functions have values less than unity at small distances between curcumin and
solvent species, $r < 0.5$~nm. In other words, this central fragment is relatively depleted of solvent in both 
solvents. Slightly stronger ``cross'' correlation between these entities is observed for ethanol
solvent. Moreover, in the case of water, figure~\ref{fig:rdf-enol-group}b, the distribution function 
possesses a strong depression at $0.5\,\mathrm{nm} < r < 1\,\mathrm{nm}$  and slowly reaches unity at larger separations. 
This feature of the distribution functions is a consequence of a cluster structure of curcumin in
water.
The site-site distributions suggest that solvent accessibility varies across 
the curcumin molecule within aggregates. Short-range solvent correlations remain visible 
around the peripheral hydroxyl groups, whereas the central fragment exhibits a more 
pronounced solvent depletion. These observations indicate that curcumin aggregates 
retain the solvent contact at certain molecular sites. Further insight into this 
heterogeneous solvation could be obtained by analysing hydrogen bonding 
between curcumin and solvent molecules, an issue that will be addressed in our future work.
Unfortunately, in general terms at present we do not have tools to evaluate quality of the description of solvation in
terms of radial distribution functions. Perhaps, more comprehensive and illuminating insights
would require simulations of other solvents and other models of curcumin solutes.
Computationally demanding ab~initio simulations, available at present for curcumin in
methanol--water solvent, see~\cite{kalchevski}, may be helpful in this aspect.

\section{Summary and conclusions}

Our study has been motivated by experimental research of curcumin solutions in water--alcohol
solvents. This kind of solute is of much importance for biomedical applications.
In this report we explored the properties of dilute curcumin solutions with ethanol--water
solvent blends by using molecular dynamics simulations with GROMACS software. 
The applied force field is the
product of efforts from different laboratories. It consists of a quite
simple OPLS-type model for curcumin molecules~\cite{Ilny-2016}, 
the TIP4P/$\varepsilon$ water model~\cite{fuentes}, and of united atom type model, 
UAM-EW, for ethanol~\cite{melgarejo}. Geometric combination rules are used to establish 
cross interactions between different species.

As the first step, we performed simulations of a pure water--ethanol mixture of 
variable composition
to verify the quality of modelling versus experimental data available from the literature.
It is shown that the results for density, for the excess mixing volume and excess mixing enthalpy,
and, finally, for the self-diffusion coefficients of species 
and the dielectric constant, are all in a very good agreement with
experimental results. This part of our report extends previous investigations of the same
solvent by using another modelling of species and combination rules~\cite{benavides,mendez}.
In this part, we have not checked the quality of theoretical predictions for the
surface tension and viscosity. These properties will be studied in our separate work.

Next, we considered a model of dilute curcumin solution with such solvent. The experimental
values for solubility of curcumin in ethanol--water mixtures at different composition 
are unknown. Therefore, we restricted our attention to a small number of solute molecules.
It is shown that overall properties of the system with solutes, e.g., the density, the dielectric
constant, and the self-diffusion coefficients of ethanol and water, do not change
much, in comparison with their counterparts describing pure solvent. Thus, the 
solutions we explore can be safely considered as dilute ones.

Concerning the behavior of curcumin solutes in solutions, we evaluated the radial distribution
function for the centers of mass of curcumin species on solvent composition. 
It is shown that the asymptotic behavior of this function changes at 
a certain composition.
The curves for the COM-COM rdfs and the corresponding coordination numbers witness
the formation of a single or multiple clusters in the water-rich solvent. By contrast, in
the ethanol-rich solvent, the curcumin molecules are mainly dispersed as monomers within
the solvent medium. Certain tendency for the formation of dimers in ethanol-rich solutions, 
 can be still elucidated dependent on solvent composition. The formation of clusters can be
captured by exploring the distribution of specific atomic groups within curcumin 
molecules as well. Here, we have shown this behavior in terms of the distribution. 

Probabilistic insights into the number of clusters and of their distribution dependent on size, 
i.e., on the number of molecules belonging to specific clusters, were discussed using
the histograms of cluster size. In contrast to water, where curcumins preferentially aggregate 
into a single or two clusters, in ethanol the distribution of clusters strongly fluctuates
with time. Therefore, we were unable to construct smooth curves for the dependence of the
self-diffusion coefficient of curcumin molecules on solvent composition.  Nevertheless, 
the percentage of monomers and of large clusters upon changes of the solvent composition was
constructed. These results show the existence of a specific solvent composition describing crossover
between intervals with dominating monomers and dominating large clusters. This  peculiar point
on the composition axis depends on the curcumin concentration in the solution.
Figure~\ref{fig:cwap} comprises the principal result of our investigation. The behavior of
curcumin solution with various composition, provided by the simulations of a rather 
simple curcumin model,
is in a qualitative agreement with  {experimentally observed trends}
for the same system in laboratory~\cite{freitas}.

Our final remarks in the manuscript refer to the structure of solvation shell of curcumin 
molecules in ethanol and water. According to our preliminary analyses, the surrounding of curcumin 
species by solvent molecules is highly heterogeneous. Apparently, the 
OH groups, attached to the ring-type fragments of curcumin
molecules, exhibit preference to attract solvent species, both in water and in ethanol.
On the other hand, the central part of a curcumin molecule containing O14-H15 and O18 atoms
apparently shows a reduced solvent accessibility. One should have in mind that the curcumin 
primitive model in question does not take into account the tautomeric equilibrium within this part 
of a molecule. In context of the dielectric properties, 
it is of interest to explore solvent polarization of the solvation layers around
the curcumin clusters in future work. 

In addition, exploration of relation between solvation of curcumin species, 
their solubility in a particular solvent and possible crystallization requires 
much more computational effort.
Certain aspects of this problem for the system in question and similar complex 
fluids with organic molecules
were recently considered in~\cite{lechinski,simoes}. 
However, much more work is necessary to bring simplified modelling of the present 
report closer to laboratory setup.
In this aspect, we would like to attract attention of the reader to a recent ab~initio
molecular dynamics simulation study of curcumin solution in water--methanol 
solvent~\cite{kalchevski}. Indeed, very many issues concerning appropriate modelling of
curcumin solutions in solvent blends and more sophisticated methodological tools 
to describe them, await results with predictive power.

\section*{Appendix}

 {Since the simulations were performed in the NPT ensemble, the molar concentrations 
	are not input parameters and can be evaluated as $c_i = N_i/(N_{\text{A}}\langle V\rangle)$ from 
	the production runs (cf. table~\ref{tab:conc}).
	Note that the molar concentration of curcumin depends on the solvent composition, even though 
	the number of solute molecules is kept constant.}
\begin{table}[!htb]
	\caption{ {Composition and concentration of curcumin solutions, $N_{\mathrm{tot}}=3000$.
			The molar concentrations are evaluated 
			as $c_{\mathrm{cur}}=N_{\mathrm{cur}}/(N_{\mathrm{A}}\langle V\rangle)$
			from the production runs, where $N_{\mathrm{A}}$ is Avogadro's constant 
			and~$\langle V\rangle$ is the average volume of the simulation box.
			The molality of the solute is
			$m_{\mathrm{cur}}=N_{\mathrm{cur}}/(N_{\mathrm{A}}M_{\mathrm{solv}})$,
			where $M_{\mathrm{solv}}$ is the mass of the solvent (water and ethanol) in the box.}}
	\label{tab:conc}
	\vspace{2ex}
	\begin{center}
		\begin{tabular}{cccccc}
			\hline\hline
			$N_{\text{cur}}$ & $X_{\text{cur}}$ & $X_{\text{eth}}$ &
			$c_{\text{cur}}$ (mol/l) & $c_{\text{cur}}$ (mg/mL) & $m_{\text{cur}}$ (mol/kg) \\
			\hline
			8 & 0.0027 & 0      & 0.141   & 51.9 & 0.1484 \\
			8 & 0.0027 & 0.4987 & 0.071   & 26.1 & 0.0834 \\
			8 & 0.0027 & 0.9973 & 0.04535 & 16.7 & 0.0580 \\
			12 & 0.004  & 0      & 0.208   & 76.6 & 0.2229 \\
			12 & 0.004  & 0.996  & 0.068   & 25.0 & 0.0872 \\
			\hline\hline
		\end{tabular}
	\end{center}
\end{table}
 {It is worth mentioning that the concentrations collected in table~\ref{tab:conc}
	are higher than the experimental solubility of curcumin in ethanol, 
	which is about $3-10$~mg/mL at ambient conditions~\cite{Tavcar2024, Shen2019, DeMarco2021}.
	However, the solubility of the model curcumin, determined by MD simulation with the force field 
	in use, is not known and may differ from the experimental one.
	Its evaluation is beyond the scope of the present work.}

\section*{Acknowledgements} 
O.P. is grateful to Magdalena Aguilar for valuable technical support of this work at
Instituto de Quimica de la UNAM. J.I. and T.P.  thank the NRFU grant
no.~2023.05/0019 for financial support.

\section*{Dedication}
This work has been prepared for the special issue of Condensed Matter Physics celebrating the 70th birthday of Dr.~Andrij Trokhymchuk.
For more than four decades, Dr.~A.~Trokhymchuk has made significant contributions 
to liquid state theory and computer simulation studies. In particular, molecular 
dynamics and Monte Carlo simulations have played an important role in his research 
since his early work, see e.g.,~\cite{adt1,adt2,adt3,adt4,adt5}. We appreciate his collaboration in several projects and extend our sincere congratulations to him.

\ukrainianpart
\title[Розчини куркуміну у водно-етанольному розчиннику]
{Вплив складу розчинника на агрегацію куркуміну у водно-етанольних сумішах: дослідження методом молекулярної динаміки
}

\author[Т.~Пацаган, Я.~Ільницький, О.~Пізіо]
{Т.~Пацаган\refaddr{label1,label1ex},
	Я.~Ільницький\refaddr{label1,label1ex},
	О.~Пізіо\refaddr{label2}
}

\addresses{
	\addr{label1} Інститут фізики конденсованих систем імені~І.~Р.~Юхновського НАН України, вул.~Свєнціцького,~1, 79011 Львів, Україна
	\addr{label1ex} Інститут прикладної математики та фундаментальних наук, Національний університет «Львівська політехніка», вул.~С.~Бандери,~12, 79013 Львів, Україна
	\addr{label2} Інститут хiмiї, Нацiональний Автономний унiверситет Мехiко,
	Сіркіто Екстеріор, 04510, Мехіко, Мексика
}

\makeukrtitle
\begin{abstract}
	Методом молекулярної динаміки досліджено мікроскопічну структуру розчинів куркуміну у водно-етанольному розчиннику змінного складу. Для енольного таутомера куркуміну використано модель типу OPLS-UA, для етанолу --- модель UAM-EW, а для води --- модель TIP4P/$\varepsilon$. Точність відтворення властивостей водно-етанольного розчинника без куркуміну оцінено шляхом порівняння з експериментальними даними.
	Показано, що досліджувані розчини куркуміну можна вважати слабоконцентрованими. Проаналізовано радіальні функції розподілу центрів мас молекул куркуміну та залежності координаційних чисел від радіуса інтегрування. За гістограмами розподілу кластерів за розмірами з'ясовано, як зміна складу розчинника впливає на агрегацію молекул куркуміну. Досліджено зміни в розподілі молекул води та етанолу навколо молекул куркуміну. Обговорено можливість співставлення передбачень моделі з експериментальними результатами, які були використані для інтерпретації формування кластерів.
	\keywords куркумін, молекулярна динаміка, модель об'єднаних атомів, вода, етанол, кластери
\end{abstract}
\lastpage

\end{document}